\documentclass[aps,prx,article,twocolumn,amsmath,amssymb,superscriptaddress,longbibliography]{revtex4-2}
\usepackage{graphicx}
\graphicspath{{./}{arXiv version/}}
\usepackage{dcolumn}   
\usepackage{bm}        
\usepackage{amssymb}   
\usepackage{amsmath}
\usepackage{mathrsfs}
\usepackage{epigraph}
\usepackage{braket}
\usepackage{gensymb}
\usepackage{lmodern}
\usepackage{ tipa }
\usepackage{bbold}
\usepackage{esint}
\usepackage{mathdots}
\usepackage{xcolor}
\usepackage{appendix}
\usepackage{multirow}
\usepackage{float}
\usepackage{physics}
\usepackage[normalem]{ulem}
\usepackage{times}

\usepackage[colorlinks=true, linkcolor=blue, urlcolor=blue, citecolor=blue]{hyperref}

\begin{document}
\title{Hysteretic Charge Order from Flat-Band Susceptibility and Anharmonic Lattice Memory} 	
\author{Haoran Yan}
\affiliation{Department of Chemistry, Emory University, Atlanta, GA 30322, USA}
\author{Wangqian Miao}
\affiliation{Department of Physics, The Pennsylvania State University, University Park, PA 16802, USA}
\affiliation{Department of Chemistry, Emory University, Atlanta, GA 30322, USA}
\author{Jin Zhao}
\affiliation{Department of Physics, Emory University, Atlanta, GA 30322, USA}
\author{Ziyan Zhu}
\affiliation{Department of Physics, Boston College, Chestnut Hill, MA, USA}
\author{Jiang-Xiazi Lin}
\affiliation{Department of Physics, Emory University, Atlanta, GA 30322, USA}
\author{Yao Wang}
\email[Correspondence should be addressed to \href{mailto:yao.wang@emory.edu}{yao.wang@emory.edu}]{}
\affiliation{Department of Chemistry, Emory University, Atlanta, GA 30322, USA}
\date{\today}
\begin{abstract} 
Flat-band electronic systems provide an ideal setting for correlated phases because the strong suppression of kinetic energy greatly enhances electronic susceptibilities. At the same time, the emergence of flat bands often coincides with metastable lattice structures that supply soft lattice modes and multiple nearby structural configurations, thereby creating a natural route to ordered states with hysteretic memory. Here, we develop a theoretical framework for such coupled electron-lattice behavior in flat-band two-dimensional materials and explore its consequences, using rhombohedral multilayer graphene as a representative example. We show that Fermi-surface nesting near a van Hove singularity can drive a stripe-like charge-density-wave instability of the flat-band electrons. Once established, this order breaks both translational and rotational symmetries and can imprint itself onto an anharmonic superlattice distortion, producing doping hysteresis, transport anisotropy, and magnetic-field suppression consistent with recent experiments. Within this picture, the observed hysteretic anisotropy reflects a subleading charge instability that becomes imprinted into a metastable lattice distortion. More broadly, the framework points to a general mechanism, together with an experimentally accessible signature, for the memory of electronic order in flat-band materials.
\end{abstract}

\maketitle

\section{Introduction}

Flat-band two-dimensional systems have become a versatile platform for exploring tunable strongly correlated states, because the suppressed kinetic energy amplifies the effects of Coulomb interactions and thereby promotes a wide range of quantum many-body phases\,\cite{bistritzer2011moire, nuckolls2024microscopic, andrei2021marvels}. Much of this progress originated in moir\'e superlattices formed by rotational misalignment or lattice mismatch in van der Waals heterostructures, where exotic phases such as fractional Chern insulators (FCIs), orbital ferromagnetism, and unconventional superconductivity have been widely observed\,\cite{cao2018unconventional,cao2018correlated,balents2020superconductivity, wang2020correlated,cai2023signatures, ju2024fractional,bernevig2025fractional}. Beyond these moir\'e platforms, the metastable crystalline stacking in rhombohedral multilayer graphene (RMG) also generates flat bands at low doping, while displacement fields continuously tune the band structure and the underlying quantum geometry. Experiments have also revealed a remarkably rich landscape of correlated and topological phases in RMG, including isospin ferromagnetism\,\cite{zhou2021half, han2023orbital, auerbach2025isospin, shi2020electronic, xie2026magnetic, aronson2025displacement, sha2024observation}, FCI phases\,\cite{lu2024fractional, lu2025extended, xie2025tunable, zhang2025moire, xiao2025thickness}, and superconductivity with possible chiral pairing\,\cite{zhou2021superconductivity, han2025signatures, han2026evidence, choi2025superconductivity, holleis2025fluctuating}.

Alongside these magnetic and superconducting states, recent experiments have uncovered symmetry-breaking stripe-like electronic order in RMG, manifested as spatially anisotropic resistance in angle-resolved transport measurements\,\cite{qin2025extreme, nguyen2025hierarchy}. Remarkably, this stripe order appears to coexist and intertwine with superconductivity, raising the possibility that the transport anisotropy and the pairing mechanism share a common microscopic origin\,\cite{nguyen2026coexisting}. A more recent experiment has further revealed that the stripe order intimately competes with spin- and valley-polarized states and is suppressed by magnetic field\,\cite{zhao2026hysteretical}. The high-resistance anisotropic state is consistently accompanied by a doping-driven hysteresis across the entire phase diagram, implying that the system retains a memory of the electronic order over a broad doping range, including regions that would otherwise be expected to exhibit ordinary Fermi-liquid behavior. Similar doping-induced hysteresis in longitudinal resistance has also been reported in several few-layer graphene systems with either moir\'e superlattices or metastable stacking structures\,\cite{zheng2023electronic, singh2026stacking}. This behavior closely parallels a recent observation in the quasi-one-dimensional quantum spin Hall insulator TaIrTe$_4$, where scanning-probe and Raman experiments attributed the hysteresis to lattice anharmonicity\,\cite{tang2026bistable}. Taken together, these observations across multiple flat-band platforms suggest a unified picture in which anisotropic and doping-hysteretic electronic orders emerge from strong electron-electron and electron-phonon interactions.

In general, these observations reveal a broader possibility of memory effects in a wide class of low-dimensional flat-band systems. In such materials, electronic susceptibilities are often strongly enhanced near van Hove singularities (VHSs), so that even relatively weak electronic interactions can drive incipient density-wave, nematic, or flavor-polarized instabilities. At the same time, the electron-lattice coupling in these flat-band regimes is typically enhanced as well\,\cite{wu2018theory, angeli2019valley, chen2024strong, li2024evolution, birkbeck2025quantum, liu2022moire, kwan2024electron, shi2025moire, liu2024electron, zhu2026microscopic}. Many of these systems also host metastable lattice structures, interfacial reconstruction modes, or moir\'e-scale structural degrees of freedom with strongly anharmonic energy landscapes\,\cite{yoo2019atomic, singh2026stacking}. When these two ingredients coexist, an electronic instability does not simply select an ordered state in an instantaneous and reversible way. Instead, it can become encoded in a metastable lattice coordinate, giving rise to memory effects, sweep-direction dependence, and first-order transitions. This provides a natural mechanism by which a sharp but otherwise reversible enhancement of electronic susceptibility can be converted into a robust hysteretic response.

In this paper, we develop a phenomenological framework for such an interplay between these two ingredients, showing how they generate a hysteretic charge order together with an anharmonic lattice memory. We take rhombohedral hexalayer graphene as a concrete realization, motivated by recent angle-resolved transport experiments. The basic picture is that, near a van Hove singularity, the Fermi surface develops nesting at selected wavevectors. This strongly enhances the charge susceptibility and drives a stripe-like CDW instability that breaks both translational and rotational symmetry. In flat-band systems, the onset of such stripe order can further induce a sizable lattice distortion toward a lower-symmetry structure whose superlattice is commensurate with the CDW order. Because the lattice structure of RMG is itself unstable, this distortion becomes trapped in a local metastable configuration by lattice anharmonicity. The resulting structural distortion can therefore survive even after the electronic order itself has vanished. This mechanism naturally produces resistivity hysteresis along the doping axis and is also consistent with the observed competition with magnetic polarizations. Although we use the microscopic model of RMG for quantitative illustration, the mechanism should apply more broadly to flat-band materials that combine VHSs with structural instability.

\section{Tight-Binding Model for Rhombohedral Multi-Layer Graphene}\label{sec:tightBinding}

To obtain quantitative predictions that can be compared directly with experiments, we use RMG as the microscopic starting point for constructing the parameters of the phenomenological model for general flat-band systems. We employ a tight-binding description based on the underlying atomic geometry, an approach widely adopted for parameterizing 2D materials\,\cite{fang2015ab,koshino2018maximally,miao2023truncated, vafek2023continuum}. In this framework, the electronic hopping integrals between different carbon $p_z$ orbitals are approximated through the Slater--Koster parametrization, whose explicit dependence on bond geometry makes it particularly suitable for incorporating lattice distortions through the modified atomic configuration\,\cite{slater1954simplified}. Specifically, the tight-binding Hamiltonian of non-interacting electrons is
\begin{equation}\label{eq:nonintHam}
\mathcal{H}_0=\sum_{lm\alpha\sigma}\sum_{l'm'\alpha'}t(\mathbf{r}_{lm\alpha}-\mathbf{r}_{l'm'\alpha'})\, c^\dagger_{lm\alpha\sigma}c_{l'm'\alpha'\sigma},
\end{equation}
where $c^\dagger_{lm\alpha\sigma}$ ($c_{lm\alpha\sigma}$) creates (annihilates) an electron at the $l$-th layer, the $m$-th unit cell, and $\alpha$-th sublattice site, with spin $\sigma=\uparrow$ or $\downarrow$. The hopping amplitude between two sites separated by $\mathbf{r}$ is explicitly approximated as
\begin{align}
   t(\mathbf{r}) = V_{pp\pi}(r)\left(1-\frac{z^2}{r^2}\right) + V_{pp\sigma}(r)\frac{z^2}{r^2}, 
\end{align}
where $z$ is the out-of-plane component of $\mathbf{r}$ and $r = |\mathbf{r}|$. The distance-dependent $\pi$- and $\sigma$-type hopping integrals are approximated by
\begin{align}
V_{pp\pi}(r) &= V_{pp\pi}^0 \, e^{q_\pi (1 - r/a_\pi)} f_c(r),\\
V_{pp\sigma}(r) &= V_{pp\sigma}^0 \, e^{q_\sigma (1 - r/a_\sigma)} f_c(r),
\end{align}
with cutoff function $f_c(r) = \left[1 + e^{(r - r_c)/l_c}\right]^{-1}.$
For the calculations presented here, we select $V_{pp\pi}^0 = -2.81\,\mathrm{eV}$ and $V_{pp\sigma}^0 = 0.48\,\mathrm{eV}$ as the overall $\pi$- and $\sigma$-type hopping strengths, together with reference bond lengths $a_\pi = 1.418\,\text{\AA}$ and $a_\sigma = 3.349\,\text{\AA}$\,\cite{herzogarbeitman2024moire}. The inclusion of long-range hopping breaks particle-hole symmetry in the model, consistent with the known electronic structure of RMG\,\cite{huang2023spin, koh2024correlated, herzogarbeitman2024moire, wolf2024magnetism, parramartinez2025nematic}.

Mimicking experiments with a perpendicular displacement field, we further consider a layer-dependent onsite potential. This field breaks inversion symmetry and generates an energy offset between different graphene layers\,\cite{herzogarbeitman2024moire}, leading to the RMG Hamiltonian $\mathcal{H}_{\rm RMG} = \mathcal{H}_0 + \mathcal{H}_D$ with
\begin{align}\label{eq:nonintHamDfield}
\mathcal{H}_D = \sum_{l,m,\alpha,\sigma} \frac{|e| d_0 D}{\epsilon_r} \left(l - \frac{N-1}{2}\right) c^\dagger_{lm\alpha \sigma} c_{lm\alpha \sigma},
\end{align}
where $D$ denotes the displacement field inside the RMG, $d_0$ is the interlayer spacing for the $N$-layer system, and $\epsilon_r$ is the dielectric constant. This term induces a tunable interlayer asymmetry and opens a gap at the charge neutral point (CNP).

\begin{figure} [!t]
\centering 
\includegraphics[width=8.5cm]{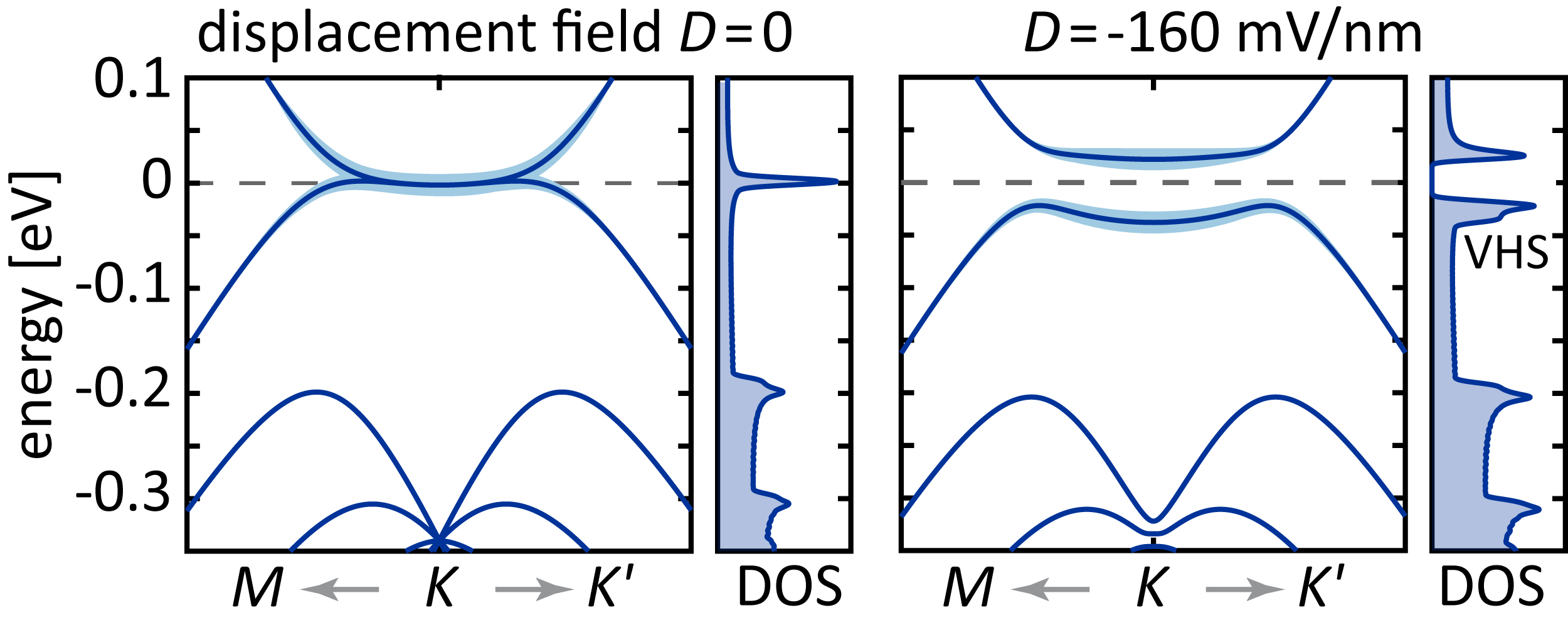} \vspace{-3mm}
\caption{Band structures of rhombohedral hexalayer graphene near valley $K$ for zero electric displacement field (left) and for a finite displacement field of $D=-160\,\text{mV/nm}$ (right). The tunable flat-band regime is highlighted. The corresponding DOS for each case is shown in the right subpanels, where the van Hove singularity relevant to this paper is marked.}
\label{fig:flatbandDOS} 
\end{figure}

For concreteness, we focus on rhombohedral hexalayer graphene ($N=6$), motivated by recent angle-resolved transport experiments\,\cite{qin2025extreme, nguyen2025hierarchy, zhao2026hysteretical}, while keeping in mind that the general framework extends beyond this specific system. Figure~\ref{fig:flatbandDOS} presents the corresponding band structure and density of states (DOS) calculated from our model. At zero displacement field ($D=0$), the rhombohedral graphene system exhibits gapless bands, with a characteristic flat-band regime near the $K$ and $K'$ points (highlighted by shading areas). Physically, these low-energy electronic states in the flat-band regime are drumhead surface states which are predominantly localized on the outermost layers\,\cite{zhang2011spontaneous,lau2021designing, zhang2024correlated, xiao2025thickness}. As a result, these states are especially sensitive to an applied displacement field compared with higher-energy states. Once a finite displacement field is introduced, a gap opens and the top valence band develops a Mexican-hat-like dispersion with accompanying Fermi-surface pockets (see the right panel in Fig.~\ref{fig:flatbandDOS})\,\cite{wolf2024magnetism,parramartinez2025nematic}.

Electrons residing in this flat band are widely believed to be responsible for the observed unconventional superconductivity\,\,\cite{chou2025intravalley,dong2026superconductivity,gaggioli2025spontaneous,li2025berry,geier2026chiral,parramartinez2025band,shavit2025ephemeral,jahin2026enhanced} and Wigner-crystal-like behavior\,\,\cite{dong2024anomalous,dong2024theory,dong2024stability,tan2024parent,zeng2024sublattice,kwan2025moire,miao2026various}. Other phenomena, however, such as orbital ferromagnetism and fractional quantum Hall effects, may also involve contributions from additional bands\,\cite{huang2023spin,wolf2024magnetism,guo2024fractional,huang2025fractional,yu2025moire}. A particularly important consequence of the flat low-energy dispersion is the emergence of a VHS near the CNP, which is central to the phenomenological mechanism developed below. At the same time, the tops of the lower bands also produce VHSs, although with smaller DOS, and these additional singularities will become relevant in the later discussion.

\section{Electronic and Lattice Instabilities}

\begin{figure}[!t]
\centering
\includegraphics[width=8.5cm]{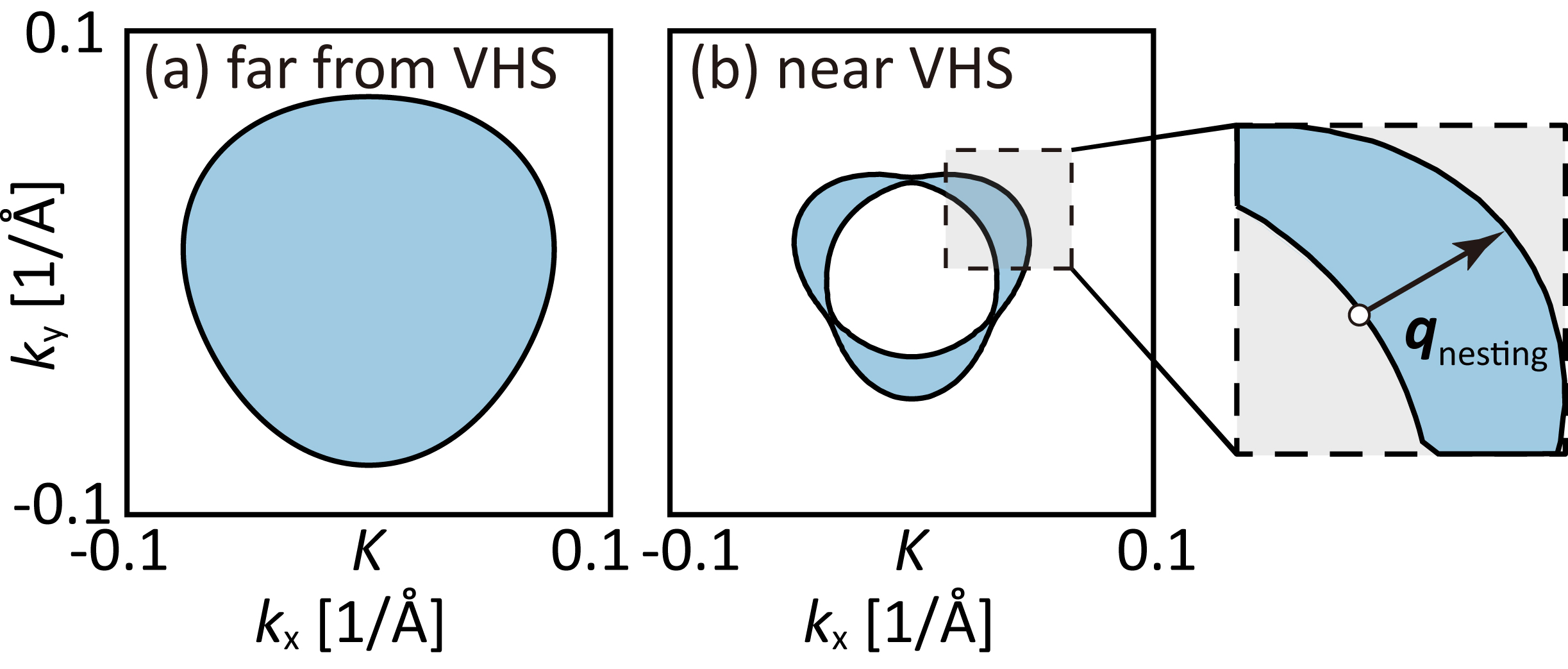}\vspace{-3mm}
\caption{Fermi surfaces of rhombohedral hexalayer graphene near the $K$ valley at displacement field $D=-160$\,mV/nm for doping of (a) $n_{\mathrm e} = -0.76 \times 10^{12}\,\mathrm{cm}^{-2}$, far from the VHS, and (b) $n_{\mathrm e} = -0.12 \times 10^{12}\,\mathrm{cm}^{-2}$, near the VHS. The zoomed-in panel illustrates one representative nesting condition of the Fermi surface at wavevector ${\vb*{q}}_{\mathrm{nesting}}$; the other two are related by $C_3$ symmetry.
}
\label{fig:FermiSurfNesting}
\end{figure}

Near the VHS regime, the strongly enhanced DOS makes the system particularly susceptible to ordering instabilities driven by electronic interactions or electron-phonon coupling. At the same time, the nature of these instabilities is strongly influenced by the geometry of the Fermi surface. When the system is hole doped into the VHS regime, the Fermi surface reconstructs into triangular pockets, as shown in Fig.~\ref{fig:FermiSurfNesting}(b). In this geometry, different segments of the pockets become locally parallel and are connected by characteristic finite wavevectors $\mathbf q_{\mathrm{nesting}}$, highlighted in the zoomed-in panel. This Fermi-surface geometry naturally favors nesting between distinct low-energy regions, thereby favoring a CDW-like ordering instability near the VHS regime.

To quantify this instability, we evaluate the static charge susceptibility within the generalized Lindhard formalism in the non-interacting limit [see Appendix \ref{app:derivationFreeEnergy}], which determines the instability in the perturbative limit:
\begin{align}\label{eq:susceptibility}
    \chi({\vb*{q}}) =\mkern-5mu\sum_{\mathbf{k}n'n\sigma}\mkern-4mu|\mkern-2mu\left\langle u_{n'\mkern-2mu,\mathbf k+{\vb*{q}},\sigma} \middle| u_{n\mathbf k\sigma}\right\rangle\mkern-2mu|^2\frac{f(\epsilon_{n\mathbf{k}})-f(\epsilon_{n',\mathbf{k}+{\vb*{q}}})}{\epsilon_{n'\mkern-2mu,\mathbf{k}+{\vb*{q}}}\mkern-2mu-\mkern-2mu\epsilon_{n\mathbf{k}}\mkern-2mu+\mkern-2mui\eta}\,.
\end{align}
Here, $n$ and $n'$ label band indices, $f(\epsilon)$ is the Fermi--Dirac distribution function, and $\eta$ is a small \textit{ad hoc} broadening parameter introduced to regularize the susceptibility. The form factor $\left\langle u_{n',\mathbf k+\mathbf q,\sigma} \middle| u_{n\mathbf k\sigma}\right\rangle$ describes the overlap between eigenstates in the corresponding bands and captures the important quantum-geometric effects present in RMG\,\cite{parramartinez2025band, jahin2026enhanced}. 

Based on the susceptibility derived from the microscopic model, we now formulate an effective Ginzburg--Landau theory for the electronic order and its associated phase transition. To simplify the treatment of potentially intertwined orders in strongly correlated materials, we restrict our discussion to the charge order associated with the dominant nesting wavevector $\mathbf q_{\mathrm{nesting}}$ and introduce the corresponding order parameter $\psi_{\vb*{q}}$. (While competing orders may need to be incorporated in a material-specific description, magnetism is absent in the $n$-$D$ regime of rhombohedral graphene considered here\,\cite{zhao2026hysteretical} 
Upon spontaneous symmetry breaking, only one of these orientations stabilizes as an ordered stripe state and therefore breaks both in-plane rotational and translational symmetries. Here, we neglect the possibility of triple-$\mathbf{q}$ order\,\cite{xie2024phase}, motivated by the extreme anisotropy observed experimentally and by unavoidable residual strain in the device. 

Although the microscopic details of the electronic interactions and wavefunctions may influence the precise ordering wavevector, such details do not affect the phenomenological model or the conclusions developed below. The electronic free energy is therefore written as
\begin{align}\label{eq:electronFreeEnergy}
\mathcal{F}_{\rm ele} = a(T,n_{\mathrm e})\abs{\psi_{\vb*{q}}}^2 + b\abs{\psi_{\vb*{q}}}^4,
\end{align}
with the quadratic coefficient depending on both temperature and doping [see Appendix \ref{app:derivationFreeEnergy} for the derivation]:
\begin{align}\label{eq:electronCoefficient}
a(T,n_{\mathrm e}) = \frac{1}{2}\left[\frac{1}{V_{\vb*{q}}} - \chi_{\vb*{q}}(T,n_{\mathrm e})\right]\,.
\end{align}
Here, $V_{\vb*{q}}$ denotes the effective electronic interaction at momentum $\vb*{q}$ after integrating out the high-energy degrees of freedom, including high-energy optical phonons. In this phenomenological description, we neglect the orbital dependence of the interaction $V_{\vb*{q}}$ and approximate it as a constant value across the relevant orbitals [see Appendix \ref{app:derivationFreeEnergy} for the detailed model parameters]. As in a standard second-order phase transition, the sign of the coefficient $a(T,n_{\mathrm e})$ determines whether the electronic order $\psi_{\vb*{q}}$ condenses, controlled by the competition between the interaction and $\chi_{\vb*{q}}(T,n_{\mathrm e})$. When $\chi_{\vb*{q}}(T,n_{\mathrm e})$ is enhanced, as it occurs near a VHS or under favorable nesting conditions, and exceeds $1/V_{\vb*{q}}$, the coefficient $a(T,n_{\mathrm e})$ turns negative. The system then develops an electronic order that breaks translational and rotational symmetries. This electronic order manifests as anisotropic resistance and is triggered only near the VHS, consistent with the stripe-like state recently observed in transport experiments\,\cite{qin2025extreme, nguyen2025hierarchy, zhao2026hysteretical}.

\begin{figure} [!t]
\centering
\includegraphics[width=8.5cm]{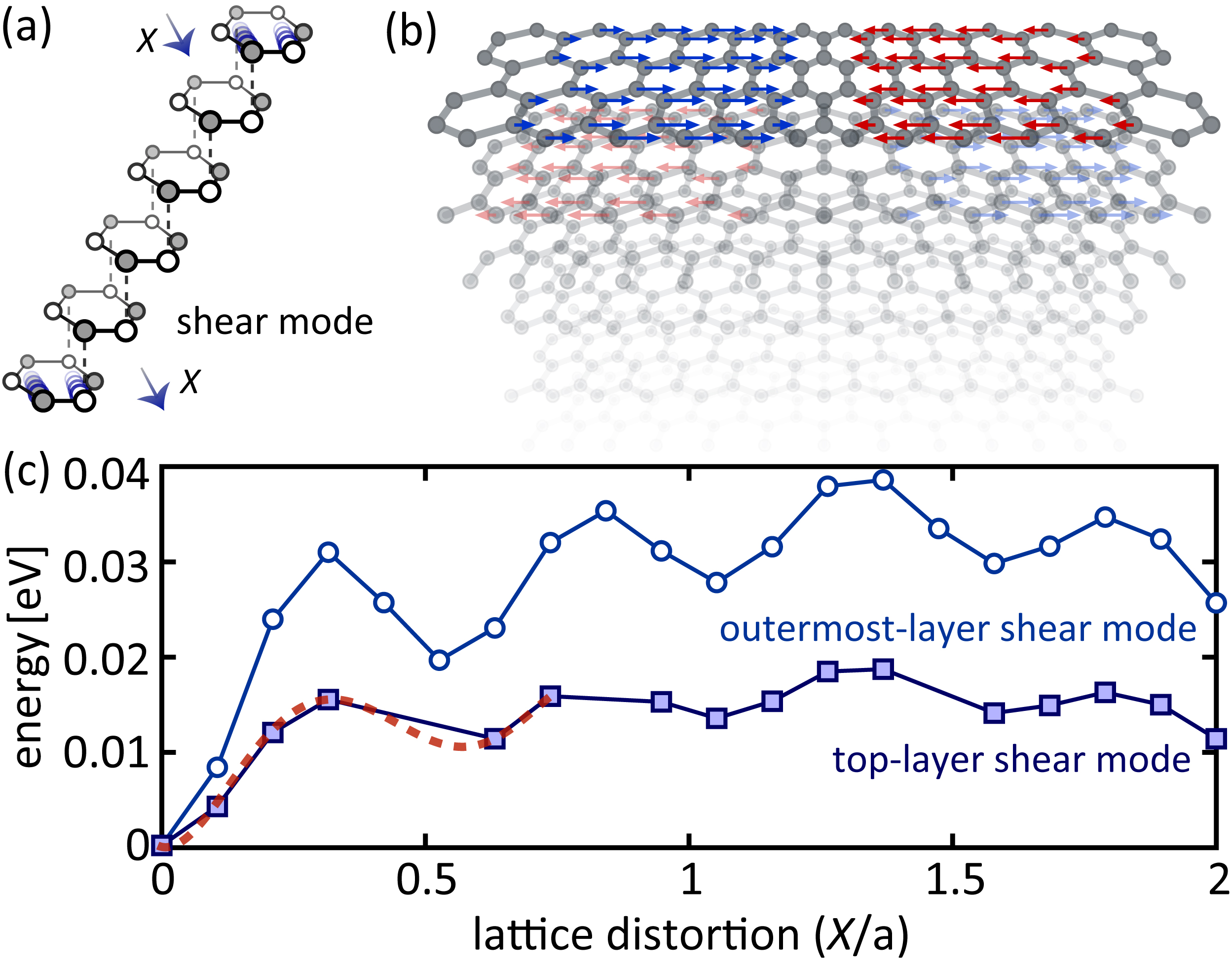}\vspace{-2mm}
\caption{(a) Schematic of the outer-layer shear mode in rhombohedral graphene. Filled and open circles represent the A and B sublattices, respectively, and the outer layers are displaced with an amplitude modulated in space by wavevector $\vb*{q}$. (b) Schematic spatial pattern of the top-layer shear-mode distortion generated by a stripe-like CDW electronic order. The periodicity is shortened for visual clarity. (c) DFT-calculated energy landscape associated with the shear-mode lattice distortion in rhombohedral hexalayer graphene, comparing the top-layer shear mode (filled squares) and the outer-layer shear mode (open circles). Dashed curves show the corresponding sixth-order phenomenological fits used in our simulations.
}
\label{fig:latticeInstability} 
\end{figure}

Beyond the spontaneous symmetry breaking discussed above, recent experiments have uncovered pronounced first-order hysteresis during the transitions into and out of the stripe states. This hysteresis is highly reproducible upon repeated sweeps along both the temperature and doping axes\,\cite{qin2025extreme, zhao2026hysteretical}, suggesting the presence of multiple metastable configurations. Importantly, the hysteresis extends into doping regimes well beyond the strongly correlated flat-band region\,\cite{zhao2026hysteretical}. Since the underlying charge-order instability relies on the high DOS near the VHS, its persistence over such a broad range suggests that the electronic instability alone cannot account for the full hysteretic behavior. We therefore propose that the electronic charge order is coupled to an additional lattice degree of freedom, a possibility that is broadly consistent with phenomena observed in graphene-based systems\,\cite{zan2024electron,chen2024strong,li2024evolution,birkbeck2025quantum,chen2018emergence, na2019direct}. In particular, rhombohedral graphene hosts an intrinsically soft lattice whose long-wavelength modes can exhibit strong anharmonicity, owing both to the structural instability of the rhombohedral stacking and interfacial effects\,\cite{singh2026stacking}. 

As a proof of principle, we present first-principles simulations of the inter-block coupling energy for representative phonon modes in rhombohedral hexalayer graphene. We first consider a layer-shearing phonon mode in which the two outermost layers move together against the middle four layers, as illustrated in Fig.~\ref{fig:latticeInstability}(a). This displacement reflects the lattice instability along the zig-zag direction. In these calculations, we consider a long-wavelength distortion with a unidirectional wavevector $q_x\sim 1/80$, whose spatial profile is shown schematically in Fig.~\ref{fig:latticeInstability}(b), with a shortened periodicity for visual clarity. Although this wavevector does not coincide quantitatively with the Fermi-surface nesting wavevector discussed in Fig.~\ref{fig:FermiSurfNesting}, because of the limitation imposed by accessible supercell sizes [see Appendix \ref{app:DFT} for details], it nevertheless captures the qualitative structure of the lattice potential relevant to our phenomenological model\,\cite{DFTwavevecNote}. As shown schematically in Fig.~\ref{fig:latticeInstability}(c), the resulting energy landscape is strongly anharmonic. Similarly, we further examine a second shear mode in which only the top layer is displaced relative to the bottom five layers. This mode exhibits even stronger anharmonicity, as shown in Fig.~\ref{fig:latticeInstability}(c), because the lattice potential confining a single layer is shallower. As the distortion increases further, the energy landscape develops multiple local minima. In principle, each of these metastable configurations could support an independent hysteretic response, provided that the coupling to the electronic order is sufficient to overcome the corresponding barriers.

\section{Two-Order Phenomenological Model for Rhombohedral Hexalayer Graphene}

Based on the above microscopic descriptions of the electronic and lattice structures in rhombohedral hexalayer graphene, we now generalize their essential features into a minimal phenomenological model. On the lattice side, we keep only the lowest-order anharmonic expansion of the lattice potential, which gives a sixth-order lattice free energy:
\begin{align}\label{eq:latticePotential}
\mathcal{F}_{\rm lat} =
\alpha \abs{X_{\vb*{q}}}^2 + \beta \abs{X_{\vb*{q}}}^4 + \gamma \abs{X_{\vb*{q}}}^6 ,
\end{align}
where $X_{\vb*{q}}$ denotes a generic lattice distortion at the nesting wavevector $\vb*{q}_{\rm nesting}$, and the higher-order terms encode the intrinsic anharmonicity. The coefficients $\alpha$, $\beta$, and $\gamma$ are treated as phenomenological parameters controlled by temperature, with values chosen to reproduce both the experimental hysteresis behavior and the DFT energy landscape [see Appendix \ref{app:latticePotential} for details]. Within the present work, the potential in Eq.~\eqref{eq:latticePotential} is designed to capture only the nearest metastable state at finite $X_{\vb*{q}}$ [see the dashed line in Fig.~\ref{fig:latticeInstability}(c)]. A material-specific microscopic description could further incorporate additional metastable configurations and couplings among different lattice modes. While these refinements may quantitatively modify  the lattice energy landscape, we expect the underlying mechanism of lattice memory to remain unchanged. We therefore neglect these additional degrees of freedom to maintain a minimal phenomenological description applicable to a broad range of material systems.

\begin{figure}[!t]
\centering
\includegraphics[width=8.5cm]{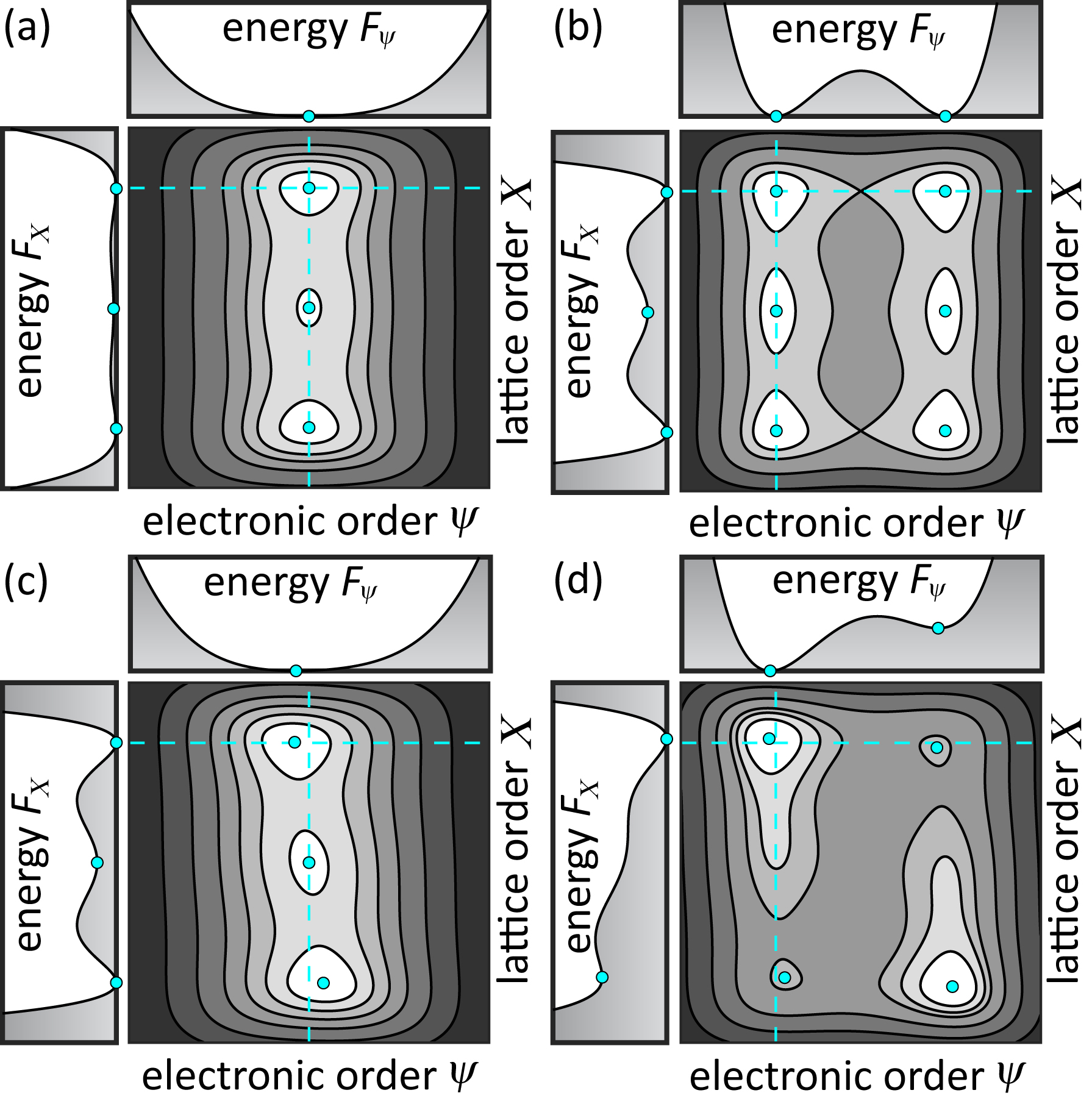}\vspace{-3mm}
\caption{ (a,b) Free-energy landscape $\mathcal{F}(\psi, X)$ in the space of electronic order $\psi$ and lattice order $X$ without electron-lattice coupling ($\lambda=0$), shown for the cases of (a) no electronic order and (b) finite electronic order. The top and left insets show the corresponding $\mathcal{F}_{\rm ele}$ and $\mathcal{F}_{\rm lat}$, obtained from the horizontal and vertical cuts marked by dashed lines. The cyan circles indicate local minima of the free-energy landscape and thus metastable electron-lattice states. (c,d) Same as in (a,b), but for finite electron-lattice coupling $\lambda$.
}
\label{fig:potentialLandscape}
\end{figure}

In the absence of electron-lattice coupling, the two-order phenomenological model $\mathcal{F}=\mathcal{F}_{\rm ele}+\mathcal{F}_{\rm lat}$ gives rise to the potential landscape illustrated in Figs.~\ref{fig:potentialLandscape}(a) and (b). When the electronic state is not ordered, corresponding to $a(T,n_{\mathrm e})>0$ in Eq.~\eqref{eq:electronFreeEnergy}, the landscape along the electronic-order ($\psi_{\vb*{q}}$) direction, \textit{i.e.}~the horizontal cut in Fig.~\ref{fig:potentialLandscape}(a), has a single minimum at $\psi_{\vb*{q}}=0$. At the same time, the lattice free energy, \textit{i.e.}~the vertical cut along the $X_{\vb*{q}}$ direction in Fig.~\ref{fig:potentialLandscape}(a), retains three local minima because of the anharmonic lattice potential. As a result, the full two-order landscape contains three metastable states, mimicking the lowest-order fitting of the lattice potential [the dashed line in Fig.~\ref{fig:latticeInstability}(c)]. Once the electronic order is established, $\mathcal{F}_{\rm ele}$ develops the familiar Mexican-hat structure with two symmetry-breaking minima. Combined with the anharmonic lattice potential, this expands the number of metastable states to six, which are adiabatically connected to the three states in Fig.~\ref{fig:potentialLandscape}(a). The adiabatic evolution of the system among these local minima under changing external tuning parameters, especially temperature and doping, determines the electronic states stabilized in the system.

To leading order, momentum conservation allows a bilinear coupling between the stripe CDW and the lattice distortion, in the form of $\mathcal{F}_{\rm ele\text{-}lat} = \lambda_{\vb*{q}} \psi_{-\vb*{q}} X_{\vb*{q}}$, where we adopt a phase convention in which both order parameters are real [see Appendix \ref{app:derivationFreeEnergy}]. Here, the effective interactions mediated by high-energy phonons have been absorbed into $V_{\vb*{q}}$ in Eq.~\eqref{eq:electronCoefficient}. To avoid double counting, we explicitly retain only the coupling to the low-frequency interlayer shear mode. Once this coupling term $\mathcal{F}_{\rm ele\text{-}lat}$ is included, the energy landscape is modified as illustrated in Fig.~\ref{fig:potentialLandscape}(c). When the electronic sector is not spontaneously ordered, the coupling simply locks the symmetry of $\psi_{-\vb*{q}}$ to that of $X_{\vb*{q}}$, where the electronic order mirrors the lattice order if any. The situation changes qualitatively once the electronic order becomes sufficiently strong. In that regime, the six distinct metastable states shown in Fig.~\ref{fig:potentialLandscape}(b) collapse into four, as illustrated in Fig.~\ref{fig:potentialLandscape}(d). This restructuring of the metastable landscape, including the adiabatic connection between unordered and ordered states, underlies the hysteretic behavior discussed later in Sec.~\ref{sec:dopingHysteresis}.

\begin{figure} [!t]
\centering 
\includegraphics[width=8.5cm]{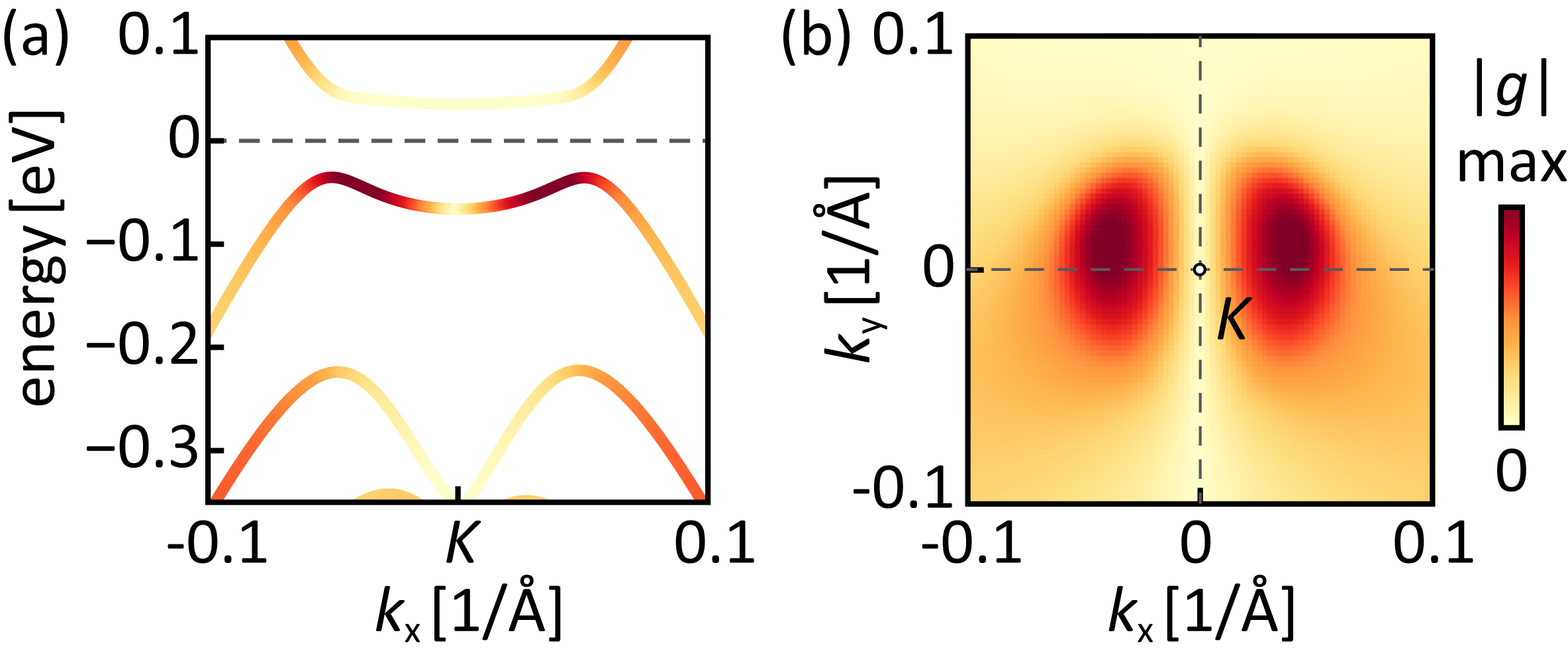} \vspace{-3mm}
\caption{(a) Band-resolved deformation potential $|\partial E_n/\partial X_{\vb*{q}}|$ for the top-layer shear-mode lattice distortion shown in Fig.~\ref{fig:latticeInstability}(b), plotted along the $k_x$ cut through valley $K$. (b) Deformation-potential profile projected onto the top valence band in the $k_x$-$k_y$ momentum space in proximity of the $K$ point.}
\label{fig:shearMode} 
\end{figure}

We note that, for a given lattice order $X_{\vb*{q}}$, the coupling constant $\lambda_{\vb*{q}}$ should not be regarded microscopically as a universal constant. Instead, it is an effective quantity derived from the underlying electron-lattice interaction vertex and, more generally, should be represented as a matrix $g_{\vb*{k}\vb*{q}}^{(mn)}$ that depends on both momentum and band indices. To gain qualitative insight into this structure, we use the band-resolved deformation profile $|\partial E_n/\partial X_{\vb*{q}}|$ as a relative measure. Fig.~\ref{fig:shearMode}(a) shows the distribution of this deformation across different bands for the top-layer shear mode $X_{\vb*{q}}$ illustrated in Fig.~\ref{fig:latticeInstability}. Within the flat-band regime, the lattice distortion acts predominantly on the first valence band on the hole-doped side. Although the present phenomenological treatment does not attempt to decompose the charge order into separate bands, this projection suggests that the effective coupling weakens as the doping moves away from the VHS [also see Fig.~\ref{fig:shearMode}(b)]. In other words, the electronic order associated with the top band is more efficiently imprinted into the lattice potential through $\mathcal{F}_{\rm ele\text{-}lat}$ than the corresponding order associated with the lower bands.

\begin{figure*} [!t]
\centering 
\includegraphics[width=18cm]{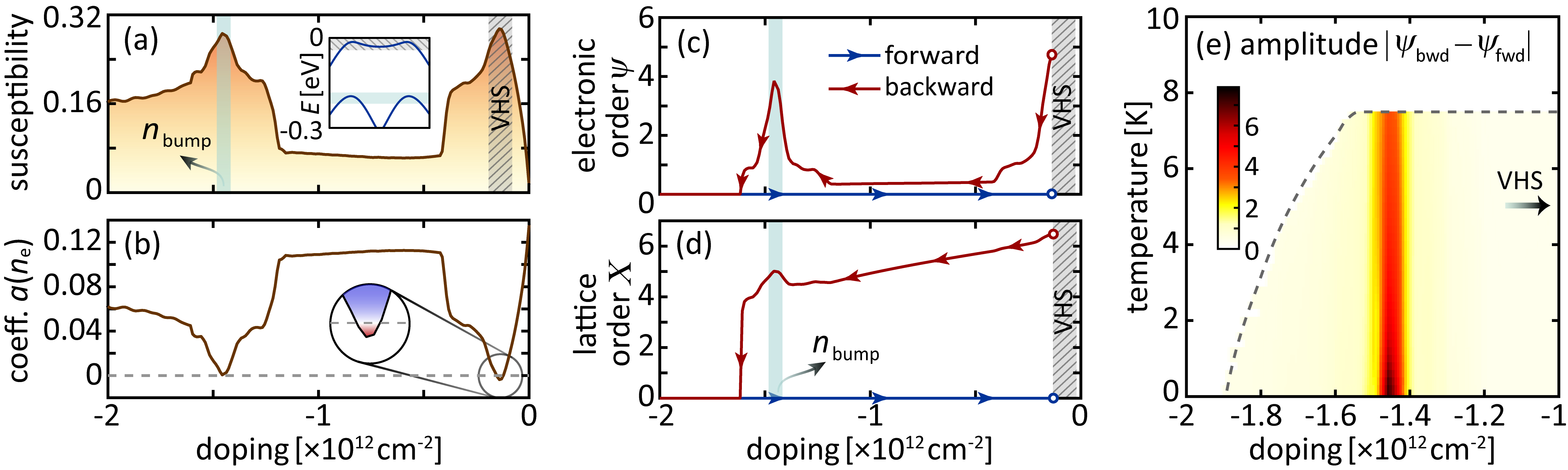}\vspace{-3mm}
\caption{(a) Doping dependence of the electronic susceptibility $\chi$ at $T=6.4$\,K. The VHS and $n_{\rm bump}$ are indicated by the shaded regimes. The inset shows the corresponding low-energy band structure in the relevant doping range, with the VHS and $n_{\rm bump}$ highlighted. (b) Doping dependence of the corresponding quadratic coefficient $a(T,n_{\mathrm e})$ under the same conditions. The zoomed-in panel highlights the sign change near the VHS induced by the enhanced susceptibility. (c,d) Forward and backward doping sweeps of (c) the electronic order $\psi_{\vb*{q}}$ and (d) the lattice order $X_{\vb*{q}}$, showing the hysteresis triggered by the VHS. The non-monotonic bump near $n_{\rm bump}$ during the backward sweep is marked. (e) Hysteresis amplitude $|\psi_{\rm bwd}-\psi_{\rm fwd}|$ in the doping-temperature plane, showing a dome-like structure near $n_{\rm bump}$. The dashed line marks the boundary of the hysteretic region. 
}
\label{fig:dopingHysteresis}
\end{figure*}

\section{Doping-Induced Hysteresis and Anisotropy}\label{sec:dopingHysteresis}

The multi-metastable-state potential landscape of this two-order model governs the evolution of the anisotropic stripe order as external conditions are varied. Because the electronic free energy in Eq.~\eqref{eq:electronFreeEnergy} undergoes spontaneous symmetry breaking when the second-order coefficient $a(T,n_{\mathrm e})$ becomes negative, the resulting order is highly sensitive to both carrier doping $n_{\mathrm e}$ and temperature $T$. These two parameters can be tuned precisely in experiments.

As discussed above, the DOS is maximized near the VHS associated with the top band, and this regime coincides with the development of Fermi-surface nesting between the two triangular pockets. Together, these two effects strongly enhance the susceptibility $\chi({\vb*{q}})$, as shown in Fig.~\ref{fig:dopingHysteresis}(a). In the presence of a phenomenological Coulomb interaction $V_{\vb*{q}}$, this singular enhancement drives $a(T,n_{\mathrm e})$ negative and triggers a large electronic order $\psi_{\vb*{q}}$ at the nesting wavevector ${\vb*{q}}$. Such an order parameter should be directly measurable by x-ray diffraction or scanning-tunneling microscopy (STM). In transport experiments, this electronic order $\psi_{\vb*{q}}$ manifests indirectly through the insulating behavior in $R_{xx}$ along the symmetry-breaking direction (denoted as the $x$ direction here, without loss of generality), while the resistance $R_{yy}$ along the orthogonal direction does not have to increase comparably. This naturally produces the anisotropic behavior recently observed near this VHS\,\cite{zhao2026hysteretical}. Because the electronic order is coupled to the lattice degrees of freedom, the onset of stripe order also induces a finite lattice distortion [see Fig.~\ref{fig:potentialLandscape}(d)]. The resulting electron-lattice order then turns into one of the two low-symmetry metastable states [see the illustration in Appendix \ref{app:FreeEnergyEvolution}].

When the doping is tuned away from the VHS, the susceptibility $\chi$ rapidly decreases, as shown in Fig.~\ref{fig:dopingHysteresis}(a). Consequently, the quadratic coefficient $a(T,n_{\mathrm e})$ in $\mathcal{F}_{\rm ele}$ quickly becomes positive as the doping is reduced. For a conventional second-order CDW transition, this would imply that the stripe order by itself disappears immediately at the critical doping $n_c$ defined by $a(T,n_c)\sim 0$. Here, however, lattice anharmonicity qualitatively changes that expectation. Once the lattice order has formed, it cannot smoothly return to the high-symmetry state. Instead, as illustrated in Fig.~\ref{fig:potentialLandscape}(c), the lattice distortion becomes trapped in a metastable low-symmetry configuration even after the electronic instability has disappeared [\textit{i.e.}~$a(T,n_{\mathrm e})> 0$]. This metastability allows the lattice order to persist over a broad doping range in which a stripe would otherwise not form spontaneously. Through electron-lattice coupling, the surviving lattice order continues to sustain a finite electronic order [see the illustration in Appendix \ref{app:FreeEnergyEvolution}], which manifests experimentally as a persistent anisotropic insulating state away from the VHS\,\cite{zhao2026hysteretical}. 

Although the VHS-triggered hysteretic mechanism proposed here should apply quite generally to flat-band systems with a VHS and a lattice instability\,\cite{tang2026bistable}, the anisotropic hysteresis observed in RMG carries a more distinctive signature tied to its specific electronic structure. This feature offers a particularly direct test of the underlying mechanism. In the regime where spontaneous electronic ordering is absent [\textit{i.e.}~$a(T,n_{\mathrm e})> 0$], the coefficient $a(T,n_{\mathrm e})$ determines the curvature of the free-energy landscape along the $\psi$ direction in Fig.~\ref{fig:potentialLandscape}(c). As a result, a smaller value of $a(T,n_{\mathrm e})$ allows the same lattice order $X$ to induce a stronger electronic order. In this sense, the amplitude of the electronic order parameter $\psi$, which can be inferred from $R_{xx}$ in transport, continues to encode the underlying electronic susceptibility through Eq.~\eqref{eq:electronCoefficient} in the upper hysteretic branch. This effect becomes especially revealing in RMG because, in addition to the dominant VHS, the electronic structure contains a secondary enhancement of the DOS and susceptibility associated with the top of the lower band, labeled $n_{\rm bump}$ in Fig.~\ref{fig:dopingHysteresis}(a) and discussed in Sec.~\ref{sec:tightBinding}. Although this secondary enhancement is not strong enough to drive a spontaneous electronic order on its own, it nevertheless leaves a clear imprint on the hysteretic regime by enhancing $\psi$ once the lattice memory has already stabilized the ordered branch. The resulting bump of the electronic order therefore reflects the proximity to a secondary incipient electronic instability at lower filling and is consistent with the experimentally observed peak in $R_{xx}$ away from the VHS\,\cite{zhao2026hysteretical}.

Because both the anisotropy and the doping hysteresis originate from the electronic susceptibility of the low-energy states, they are naturally sensitive to temperature through the thermal redistribution of electronic occupation. As the temperature rises, the susceptibility $\chi$ near the VHS is rapidly suppressed. This in turn drives the GL coefficient $a(T,n_{\mathrm e})$ of the electronic free energy $\mathcal{F}_{\rm ele}$ from negative to positive, eliminating the spontaneous CDW instability and causing the anisotropy to disappear at a critical temperature $T_c$. (For the specific set of model parameters used here, we obtain $T_c = 7.6$\,K; however, the precise value is not essential, since the main point is the general qualitative behavior.) At the same time, increasing temperature also suppresses the susceptibility at $n_{\rm bump}$, corresponding to the top of the second band. Consequently, both the amplitude of the hysteresis, reflected in $R_{xx}$, and its extent along the doping axis decrease as the system approaches $T_c$. Together, these effects produce a dome-like structure in the $T$-$n_{\mathrm e}$ phase diagram.

\section{Magnetic Suppression of Charge Order}\label{sec:magneticField}

In our framework, the stripe-like charge order near the VHS is governed by the charge susceptibility $\chi({\vb*{q}})$, which is set mainly by the Fermi-surface nesting condition. A direct implication is that any external perturbation that distorts or weakens this nesting should suppress the susceptibility and thereby reduce the anisotropy. This prediction can be tested experimentally through the dependence on magnetic field or on spin-valley polarization of the electronic states, thereby providing a direct check of the mechanism proposed above.
 
\begin{figure} [!t]
\centering 
\includegraphics[width=8.5cm]{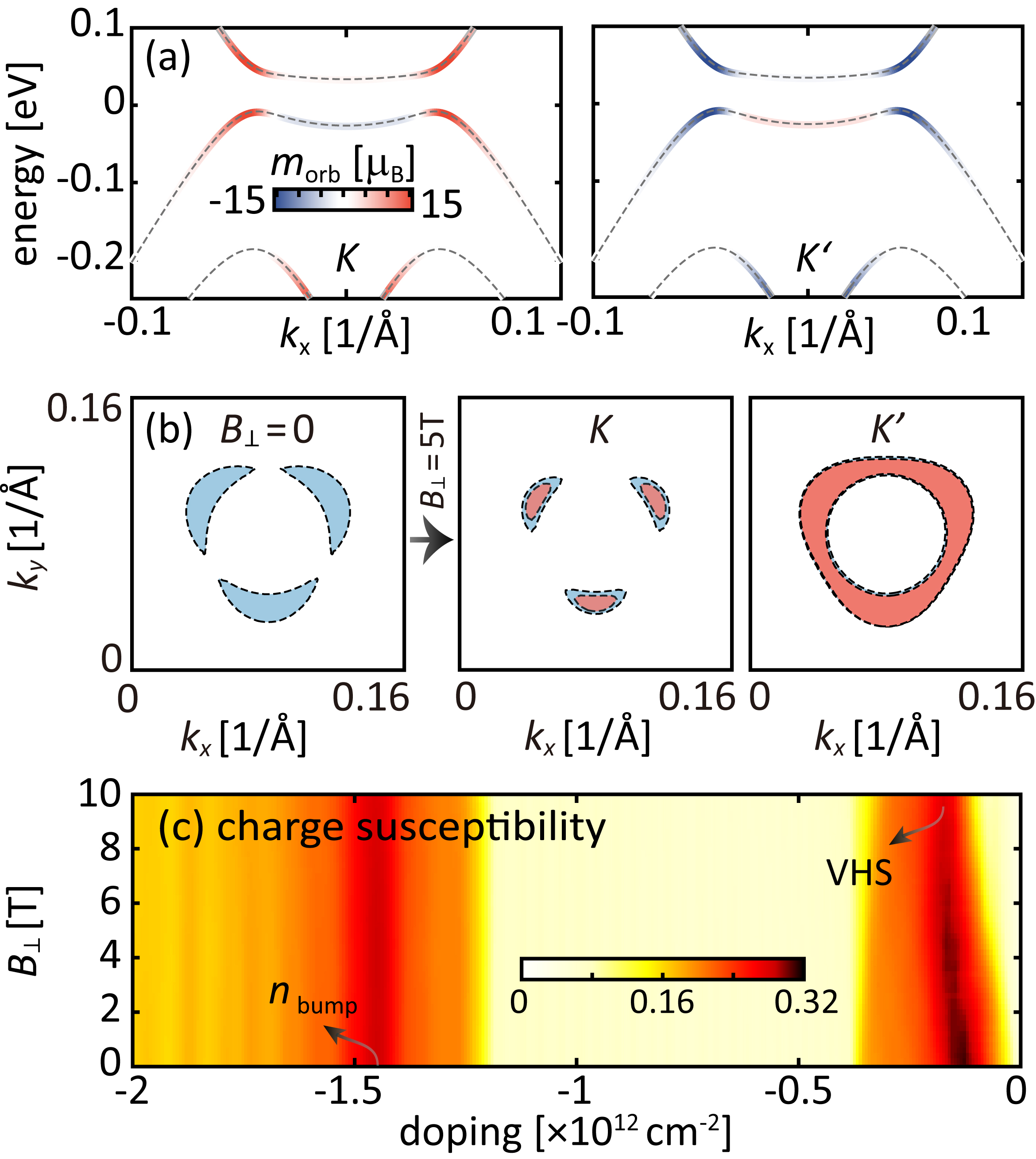}\vspace{-3mm}
\caption{
(a) Distribution of orbital magnetic moment across three low-energy bands for $K$ (left) and $K^\prime$ (right) valleys, respectively. (b) Fermi surfaces near the VHS without magnetic field (left) and under magnetic field $B_\perp=5$\,T. Red and blue represent spin up and down sectors, respectively. (c) Real part of the electronic susceptibility as a function of doping and magnetic field at $T=6.4$\,K, showing the progressive suppression with increasing magnetic field. 
}
\label{fig:magneticFieldChi}
\end{figure}

Here, we consider a weak out-of-plane field $B_{\perp}$, which couples to the low-energy bands. At leading order, the field couples through both orbital and the $z$ component of spin Zeeman terms, producing the linear energy shift
\begin{equation}
\Delta E_{n \sigma \tau}(\mathbf{k}) = - m_{n\tau}^{z}(\mathbf{k}) B_{\perp} +  g_s S_\sigma \mu_B B_{\perp}\,,
\end{equation}
where $m_{n\tau}^{z}(\mathbf{k})$ is the band-resolved out-of-plane orbital magnetic moment for the $n$-th band\,\cite{ceresoli2006orbital,xiao2005berry}, $\tau=\pm$ labels the two valleys, and $S_{\uparrow/\downarrow}=\pm1/2$ labels the spin. The simulated distribution of orbital magnetic moment is shown in Fig.~\ref{fig:magneticFieldChi}(a). The orbital moments of the conduction and valence bands are consistent with the orbital magnetization observed by scanning-SQUID measurements in rhombohedral graphene\,\cite{auerbach2025isospin, sheekey2026visualizing}. Because time-reversal symmetry requires $m_{n,+}^{z}(\mathbf{k})=-m_{n,-}^{z}(-\mathbf{k})$, the orbital Zeeman term shifts the two valleys in opposite directions. While both orbital and spin moments contribute to this Zeeman energy offset, the valley-contrasting orbital response is especially important in RMG, where the orbital magnetic moment can substantially exceed the bare spin-Zeeman contribution\,\cite{huang2023spin}.

The energy offset induced by $B_\perp$ suppresses the electronic susceptibility through two complementary mechanisms. First, the original VHS in the DOS is split into two smaller peaks associated with two different valleys, thereby lowering the DOS at the VHS. Second, the relative displacement of the valley-resolved Fermi surfaces distorts the original nesting condition, so that the CDW ordering wavevector can no longer efficiently connect the relevant low-energy states in both valleys simultaneously. As illustrated in Fig.~\ref{fig:magneticFieldChi}(b), when the valley $K$ sector is tuned to the VHS and develops a nested Fermi surface, the valley $K'$ sector is already detuned away from the VHS and no longer remains nested, thereby blocking part of the available scattering channels. The combined effect is a suppression of the charge susceptibility $\chi({\vb*{q}})$ and a shift of the VHS toward the hole doping side, as the magnetic field increases [see Fig.~\ref{fig:magneticFieldChi}(c)]. Because the orbital magnetic moments and the nesting condition are most strongly developed near the VHS, the magnetic-field-induced suppression of susceptibility is correspondingly more pronounced there than near $n_{\rm bump}$.

\begin{figure} [!t]
\centering 
\includegraphics[width=\columnwidth]{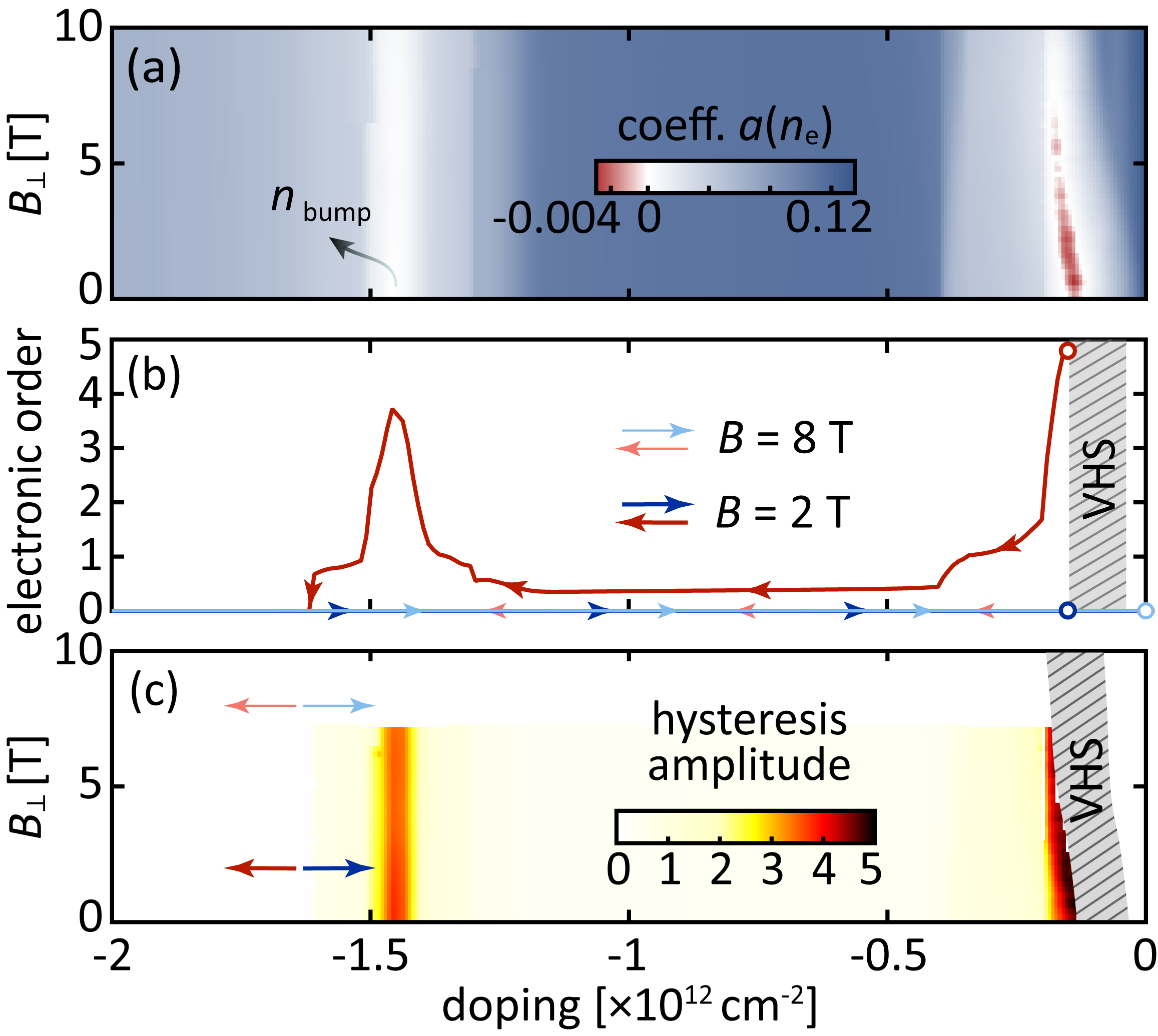}\vspace{-2mm}
\caption{(a) Quadratic coefficient $a(T,n_{\mathrm e})$ of the electronic free energy in the $n$-$B_\perp$ plane. (b) Doping hysteresis loops of the electronic order for $B_\perp = 2$\,T to $8$\,T. (c) Electronic hysteresis amplitude $|\psi_{\mathrm{bwd}}-\psi_{\mathrm{fwd}}|$ in the same parameter space as (a). The hysteretic region collapses at the critical field $B_\perp = 7.4$\,T. The two loops presented in (b) are highlighted here. 
}
\label{fig:magneticDepHyst}
\end{figure}

This reduced susceptibility is then translated into an increase in the quadratic coefficient $a(T,n_{\mathrm e})$ of the electronic free energy $\mathcal{F}_{\rm ele}$ in Eq.~\eqref{eq:electronFreeEnergy}. Since the magnetic-field effect on the susceptibility at $n_{\rm bump}$ is relatively weak, $a(T,n_{\rm bump})$ does not vary appreciably with magnetic field. In contrast, the rapid suppression of the $\chi({\vb*{q}})$ near the VHS drives $a(n_{\rm VHS})$ from negative to positive at $T=6.4$\,K [see Fig.~\ref{fig:magneticDepHyst}(a)], apart from the energy offset caused by the magnetic field. Once this occurs, the electronic CDW order can no longer spontaneously develop near the VHS, and, accordingly, the hysteresis disappears at the corresponding critical magnetic field. 

Figure \ref{fig:magneticDepHyst}(b) presents representative results at two different magnetic fields ($B_\perp=2$\,T and 8\,T) for $T=6.4$\,K. Compared with the zero-field hysteresis shown in Fig.~\ref{fig:dopingHysteresis}(c), a moderate increase in magnetic field does not substantially modify the overall hysteresis shape, except for quantitatively weakening the electronic order. Once the magnetic field reaches a critical value of $B_\perp = 7.4$\,T, the order is completely suppressed. The hysteresis amplitude over a range of magnetic fields and doping values is summarized in Fig.~\ref{fig:magneticDepHyst}(c), which reveals a sharp field-induced boundary of the doping-hysteretic regime. The onset of this hysteresis loop, which is triggered by the VHS, is pushed slightly toward higher doping by increasing $B_\perp$. This evolution of the phase boundary, together with the sharp transition, is consistent with experiment and further supports the underlying CDW origin of the hysteretic anisotropy\,\cite{zhao2026hysteretical}. We also note that the actual critical field is expected to be significantly smaller than the value obtained in our simulation, because additional ferromagnetic interactions, not included in the model of Sec.~\ref{sec:tightBinding}, would further stabilize the spin-valley-polarized order that competes with the CDW.

In addition to an external magnetic field, spontaneous spin and valley polarization can likewise suppress the CDW instability by acting as an effective internal exchange field. In a fully spin- and valley-polarized regime, such as the quarter-metal phase in RMG, only one spin--valley component remains near the Fermi level over a broad doping range\,\cite{huang2023spin, koh2024correlated, parramartinez2025band, miao2026various}. The corresponding low-energy DOS is therefore reduced to approximately $25\%$ of its unpolarized value. Since the charge susceptibility scales with the area of the low-energy phase space available for scattering, $\chi({\vb*{q}})$ in Eq.~\eqref{eq:susceptibility} is expected to be suppressed accordingly by approximately a comparable factor. The residual $25\%$ charge susceptibility is then insufficient to sustain the CDW instability, causing both the electronic order and the associated lattice-induced hysteresis to disappear once the system becomes polarized. If an external out-of-plane magnetic field $B_\perp$ is subsequently applied opposite to the internal polarization, it can partially compensate the internal ferromagnetic-exchange-induced splitting and transiently restore the phase space required for charge ordering. The CDW can therefore re-emerge only within a narrow field window around the coercive field, producing a re-entrant hysteretic regime analogous to the Jaccarino--Peter effect\,\cite{jaccarino1962ultra,meul1984observation,uji2001magnetic,ran2019extreme,helm2024field,yang2026field,vu2026reentrant}. This re-entrant behavior near $B_c$ is consistent with recent experimental observations\,\cite{zhao2026hysteretical}. It also provides a way to distinguish the present charge-order scenario from recently proposed metallic Wigner crystal mechanisms, in which polarization or magnetic field would generally be expected to enhance localization rather than suppress the ordered state\,\cite{kim2024defect,dong2026crystals,feng2026self,kim2026shape}.

\section{Discussions and Outlook}

The charge-order and phonon-anharmonicity framework proposed here provides a unified microscopic route to the recently observed anisotropic resistivity, doping-induced hysteresis, and suppression by magnetic field or polarization\,\cite{tang2026bistable, qin2025extreme,nguyen2025hierarchy,zhao2026hysteretical}. Although the present model is phenomenological and does not exclude alternative mechanisms, it is microscopically grounded in two key ingredients: Fermi-surface nesting and a metastable lattice structure. Together, these ingredients suggest a broader physical setting in which similar memory behavior may arise. More generally, 2D flat-band materials can provide such a setting because strong electronic correlations may coexist with interfacial lattice instability. In this case, if the electron-lattice coupling is sufficiently strong to overcome the barriers between different metastable lattice states, the discussed anisotropy and doping hysteresis should be expected. A representative example is TaIrTe$_4$, where a similar doping-induced stripe order and hysteresis have been observed, with the triggering doping occurring at a VHS and with direct evidence for lattice bistability\,\cite{tang2026bistable}. In graphene-based systems, doping-induced hysteresis has also been reported in bilayer graphene-hBN heterostructures and tetralayer graphene systems\,\cite{zheng2023electronic, singh2026stacking}. In those systems, the hysteresis has been attributed to lattice metastability either between graphene layers or between graphene and the substrates, although direct evidence remains limited. While these materials may not exhibit the same anisotropic stripe order discussed in this paper, other electronic instabilities, including excitonic order and ferroelectricity, have been suggested to play the dominant role and to couple to the lattice.

More importantly, the experimental observation of the mechanism described above provides indirect evidence that electron-lattice coupling plays an important role in RMG. This perspective is consistent with recent evidence for strong polaronic dressing in twisted bilayer graphene, another flat-band 2D platform\,\cite{chen2024strong,li2024evolution,birkbeck2025quantum}. In RMG, multiple competing orders have now been observed, including orbital ferromagnetic and Chern insulating states, anisotropic stripe order, and chiral superconductivity. Their coexistence and competition resemble the intertwined phenomena widely discussed in cuprates\,\cite{fradkin2015colloquium, davis2013concepts, ghiringhelli2012long, arpaia2019dynamical, comin2015symmetry, lee2021spectroscopic}, and likewise raise the question of the origin of superconductivity\,\cite{jiang2019superconductivity, chung2020plaquette}. On the one hand, ferromagnetic fluctuations are believed to favor spin-triplet pairing, although whether a true long-range ordered state can be established remains to be verified by large-scale numerical simulations\,\cite{xu2024coexistence, jiang2021ground}. On the other hand, electron-phonon coupling has already been shown to induce spin-triplet superconductivity in RMG within weak-coupling BCS theory\,\cite{zan2024electron}. These two pairing mechanisms are not mutually exclusive: in fact, large-scale DMRG simulations of strongly correlated models have shown that the cooperation between strong electronic interactions and phonon-mediated pairing can stabilize $p$-wave superconductivity in quarter-filled 1D systems\,\cite{qu2022spin}. This result may be connected to the recent observation that spin-triplet pairing is enhanced when a quasi-1D stripe pattern forms in the normal state\,\cite{qin2025extreme}. However, detailed numerical simulations specific to the RMG electronic and lattice structure will be required to draw any firm conclusion.

While our theoretical framework is consistent with existing experimental observations, direct experimental confirmation of charge modulation and electron-lattice coupling is still needed. One important direction would be to look for stripe patterns in STM measurements or band folding in nanoARPES measurements, although both types of measurements are generally challenging in devices that require top and bottom gating. Another route is to probe polaronic dressing and phonon anharmonicity through Raman spectra, where they may appear as phonon softening and abrupt changes of phonon branches. A more indirect signature is the temperature dependence of resistivity. In general, linear temperature dependence is often regarded as evidence of phonon effects when the temperature is sufficiently higher than the relevant phonon energy. In RMG, however, this signature may be difficult to identify directly if the phonon anharmonicity is strong, because superlinear behavior arising from anharmonic energy levels can mask the distinction between linear and higher-order temperature dependences. Finally, from the perspective of sample engineering, lattice anharmonicity should be sensitive to the substrate environment. As a result, both the substrate material and the alignment angle are expected to have a strong influence on the observed hysteresis and anisotropy. These considerations suggest several concrete experimental directions that can test or falsify the present framework.

\section*{Acknowledgements}
We thank Allan MacDonald and Andrea Young for insightful discussions. This work is primarily supported by the National Science Foundation (NSF) award DMR-2601310. H.Y. also acknowledges partial support from the Air Force Office of Scientific Research Young Investigator Program under grant FA9550-23-1-0153. The simulations presented in this paper used resources of the National Energy Research Scientific Computing Center, a U.S. Department of Energy Office of Science User Facility located at Lawrence Berkeley National Laboratory, operated under Contract No.~DE-AC02-05CH11231.

\section*{Data Availability}
The data that support the findings of this study are available from the corresponding author upon reasonable request.

\appendix

\section{Derivation of the Electronic Free-Energy Model}\label{app:derivationFreeEnergy}

In this section, we derive the effective electronic free-energy model  of Eq.~\eqref{eq:electronFreeEnergy} from a microscopic electronic description. For convenience, we diagonalize the Hamiltonian in Eqs.~\eqref{eq:nonintHam}-\eqref{eq:nonintHamDfield} after Fourier transforming into reciprocal space as
\begin{equation}
\mathcal{H}_{\rm RMG}=\sum_{ n,\mathbf{k},\sigma}\epsilon_{n\mathbf{k}}\,c^\dagger_{n,\mathbf{k},\sigma}c_{n,\mathbf{k},\sigma}\,,
\end{equation}
where $c_{n\mathbf{k}\sigma}$ is the annihilation operator for the Bloch eigenstate of band $n$ and the valley indices are absorbed into momentum $\mathbf{k}$. In the band representation, $\epsilon_{n,\mathbf{k}}$ denotes the diagonal dispersion of the noninteracting electrons. Here, we neglect the spin-orbit coupling, so the bands remain spin degenerate except when the external Zeeman terms discussed in Sec.~\ref{sec:magneticField} are included.

To capture the low-energy density-wave-like ordering instability, we then consider the effective interaction in the density channel. This term incorporates both the bare Coulomb interactions among electrons and the residual interactions mediated by high-energy phonons. It takes the form
\begin{equation}\label{eq:appInteraction}
    \mathcal{H}_{\mathrm{int}}=-\frac12\sum_{\mathbf q}V_{\mathbf q}\rho_{-\mathbf q}\rho_{\mathbf q},
\end{equation}
where $V_{\mathbf q}$ denotes the effective interaction strength and $\rho_{\mathbf q}$ is the density operator projected onto the band basis,
\begin{equation}
    \rho_{\mathbf q}=\sum_{\mathbf k,n^\prime,n,\sigma}\left\langle u_{n^\prime,\mathbf k+{\vb*{q}},\sigma}\middle|u_{n,\mathbf k,\sigma}\right\rangle c^\dagger_{n^\prime,\mathbf{k}+{\vb*{q}},\sigma} c_{n\mathbf{k}\sigma}.
\end{equation}
Here, the form factor encodes the structure of the Wannier-basis wavefunctions and thus carries the information of the non-trivial quantum geometry in RMG\,\cite{parramartinez2025band, jahin2026enhanced}.

The microscopic origin of $V_{\mathbf q}$ can be understood by integrating out the electronic and lattice degrees of freedom outside the low-energy subspace. In particular, high-energy phonons mediate an attractive interaction between low-energy electrons. To derive this contribution explicitly, we start from the imaginary-time action of the high-energy phonons within the harmonic approximation,
\begin{equation}
S_{\rm ph}=\frac{1}{2}\int d\tau\sum_{\nu,\mathbf q}M_\nu\left[\left|\partial_\tau Q_{\nu,\mathbf q}\right|^2+\Omega_{\nu,\mathbf q}^2|Q_{\nu,\mathbf q}|^2\right],
\end{equation}
where $Q_{\nu,\mathbf q}$ denotes the displacement of phonon mode $\nu$ with momentum $\mathbf q$, effective mass $M_\nu$, and frequency $\Omega_{\nu,\mathbf q}$.

Considering a linear coupling between each phonon mode and the electronic density, we express the phonon-dependent part of the action in Matsubara frequency space as
\begin{equation}\label{eq:highEnergyPhononCoupling}
\begin{aligned}
S_{\rm tot}=&\sum_{\nu,\mathbf q,m}\Big[\frac{M_\nu}{2}(\omega_m^2+\Omega_{\nu,\mathbf q}^2)|Q_{\nu,\mathbf q}(i\omega_m)|^2\\
&+g_{\mathbf q}^{(\nu)}Q_{\nu,-\mathbf q}(-i\omega_m)\rho_{\mathbf q}(i\omega_m)\Big],
\end{aligned}
\end{equation}
where $g_{\mathbf q}^{(\nu)}$ denotes the electron--phonon coupling for mode $\nu$ and $\omega_m=2\pi mT$ is the bosonic Matsubara frequency. Integrating out the high-energy phonons yields a retarded density-density interaction in the effective electronic action,
\begin{equation}
\Delta S=-\frac{1}{2}\sum_{\nu,\mathbf q,m}|g_{\nu,\mathbf q}^{(\nu)}|^2D_{\nu,\mathbf q}(i\omega_m)|\rho_{\mathbf q}(i\omega_m)|^2,
\label{eq:high_phonon_integration}
\end{equation}
where $D_{\nu,\mathbf q}(i\omega_m)=[M_\nu(\omega_m^2+\Omega_{\nu,\mathbf q}^2)]^{-1}$ is the phonon propagator. For the low-energy electronic processes considered here, the relevant frequency transfers satisfy $|\omega_m|\ll\Omega_{\nu,\mathbf q}$. We can therefore approximate the phonon propagator by its static limit, leading to an instantaneous effective electronic interaction
\begin{equation}
\Delta\mathcal H_{\rm int}\approx-\frac{1}{2}\sum_{\nu,\mathbf q}|g_{\nu,\mathbf q}^{(\nu)}|^2D_{\nu,\mathbf q}(0)\rho_{-\mathbf q}\rho_{\mathbf q}.
\end{equation}
This phonon-mediated attraction provides the dominant contribution to the effective interaction $V_{\mathbf q}$ in Eq.~\eqref{eq:appInteraction}.

To obtain the effective free energy, we introduce a set of mean-field order parameters $\{\psi_{\mathbf q}\}$ in the density channel and decouple the interaction term through a Hubbard--Stratonovich (HS) transformation,
\begin{equation}
e^{-\beta \mathcal{H}_{\mathrm{int}}}=\prod_{\mathbf q}\int\mathcal D[\psi_{\mathbf q}]e^{-S[c,c^\dagger,\psi_{\mathbf q}]} ,
\end{equation}
with the auxiliary-field action
\begin{equation}\label{eq:appHSField}
S[c,c^\dagger,\psi_{\mathbf q}]=\frac{|\psi_{\mathbf q}|^2}{2V_{\mathbf q}}+\psi_{-\mathbf q}\rho_{\mathbf q}.
\end{equation} 
Integrating out the electronic degrees of freedom then gives the effective electronic free energy,
\begin{equation}\label{eq:effAction}
e^{-\beta \mathcal{F}_{\mathrm{ele}}}=\int \mathcal D[c,c^\dagger]e^{-S[c,c^\dagger,\psi_{\mathbf q}]} ,
\end{equation}
or, equivalently,
\begin{equation}\label{eq:effFreeEnergy}
\mathcal F_{\mathrm{ele}}=\sum_{\mathbf q}\frac{|\psi_{\mathbf q}|^2}{2V_{\mathbf q}}-T\,\mathrm{Tr}\ln\left(G_0^{-1}+\Sigma_\psi\right).
\end{equation}
Here, $G_0$ is the Green's function of the noninteracting electrons governed by $\mathcal{H}$ and $\Sigma_\psi=\psi_{-\mathbf q}\left\langle u_{m,\mathbf k+{\vb*{q}},\sigma}\middle|u_{n,\mathbf k,\sigma'}\right\rangle \delta_{\sigma\sigma'}$ describes the scattering vertex generated by the density-wave order parameter.

In the weak-coupling limit, expanding the Eq.~\eqref{eq:effFreeEnergy} to the leading order yields
\begin{equation}\label{eq:appQuadraticTrace}
\mathcal F_{\mathrm{ele}}\approx\sum_{\mathbf q}\frac{|\psi_{\mathbf q}|^2}{2V_{\mathbf q}}-\frac{1}{2}\sum_{\mathbf q}\chi_{\vb*{q}}|\psi_{\mathbf q}|^2.
\end{equation}
Here, the coefficient $\chi_{\vb*{q}}$ is precisely the susceptibility introduced in Eq.~\eqref{eq:susceptibility} of the main text,
\begin{align}
    \chi({\vb*{q}}) =\mkern-6mu\sum_{\mathbf{k}n'n\sigma}\mkern-5mu|\mkern-2mu\left\langle u_{n'\mkern-2mu,\mathbf k+{\vb*{q}},\sigma} \middle| u_{n\mathbf k\sigma}\right\rangle\mkern-2mu|^2\frac{f(\epsilon_{n\mathbf{k}})\mkern-2mu-\mkern-2muf(\epsilon_{n',\mathbf{k}+{\vb*{q}}})}{\epsilon_{n'\mkern-2mu,\mathbf{k}+{\vb*{q}}}\mkern-2mu-\mkern-2mu\epsilon_{n\mathbf{k}}\mkern-2mu+\mkern-2mui\eta}\,.
\end{align}
The quadratic term reproduces the electronic free-energy coefficient given in Eq.~\eqref{eq:electronCoefficient}, i.e.~$a_{\mathbf q}(T,n_\mathrm e) = 1/2V_{\vb*{q}} - \chi_{\vb*{q}}(T,n_\mathrm e)/2$. In our calculations, we estimate the effective intra-valley interaction to be $V_{\vb*{q}} = 3.48$\,eV, a value of the same order as the critical Hubbard interaction reported in Ref.~\onlinecite{braz2024competing}. Retaining the next nonvanishing term in the expansion of Eq.~\eqref{eq:effFreeEnergy} produces the quartic contribution and leads to the Ginzburg--Landau free energy,
\begin{equation}
\mathcal F_{\mathrm{ele}}(T,n)=\sum_{\mathbf{q}}\left[a_{\mathbf q}|\psi_{\mathbf q}|^2+b_{\mathbf q}|\psi_{\mathbf q}|^4+\mathcal{O}(|\psi_{\mathbf q}|^6)\right]\,.
\end{equation}
where the quartic coefficient is set to $b_{\mathbf q}=3.33 \times 10^{-4}$ in our calculation.

We now explicitly consider the coupling between the electronic density and the low-frequency interlayer shear mode $X_{\mathbf q}$, which was excluded from the high-energy phonon contribution in Eq.~\eqref{eq:highEnergyPhononCoupling}. The resulting Hamiltonian reads $\mathcal{H}=\mathcal{H}_{\rm RMG}+\mathcal{H}_{\mathrm{int}}+\mathcal{H}_{\mathrm{e-ph}}$. Here, $\mathcal{H}_{\mathrm{e-ph}}=\sum_{\mathbf q}g_{\mathbf q}X_{-\mathbf q}\rho_{\mathbf q}$, where $g_{\mathbf q}$ denotes the electron-phonon coupling strength projected onto the density operator. Because this coupling is linear, it can be incorporated into the HS transformation as an external source:
\begin{equation}
e^{-\beta (H_{\mathrm{int}}+H_{\mathrm{e\text{-}ph}})}
=\prod_{\mathbf q}\int\mathcal D[\psi_{\mathbf q}] e^{-\frac{\left|\psi_{\mathbf q}+g_{\mathbf q}X_{-\mathbf q}\right|^2}{2V_{\mathbf q}}+\psi_{-\mathbf q}\rho_{\mathbf q}}\,.
\end{equation}
The corresponding action and free energy are therefore analogous to Eqs.~\eqref{eq:effAction}-\eqref{eq:appQuadraticTrace}, except for the shift induced by the lattice field. The resulting free energy becomes
\begin{eqnarray}\label{eq:freeEnergyEPC}
\mathcal F&\approx&\sum_{\mathbf q}\frac{\left|\psi_{\mathbf q}+g_{\mathbf q}X_{-\mathbf q}\right|^2}{2V_{\mathbf q}}+\frac{T}{2}\mathrm{Tr}\left( G_0\Sigma_\psi G_0\Sigma_\psi \right).\nonumber\\
&=&\mathcal F_{\mathrm{ele}}+\sum_{\mathbf q} \lambda_{\vb*{q}} X_{-\mathbf q}\psi_{\mathbf q} + \sum_{\mathbf q}\frac{g_{\mathbf q}^2}{2V_{\mathbf q}}|X_{-\mathbf q}|^2,
\end{eqnarray}
where $\lambda_{\vb*{q}} = g_{\vb*{q}} / V_{\mathbf q}$ is the renormalized coupling coefficient. In our calculation, we adopt $\lambda_{\vb*{q}} = 0.016$. 

It is important to emphasize that Eq.~\eqref{eq:freeEnergyEPC} does not yet include the intrinsic lattice energy of the phonons, which is expected to be anharmonic, as discussed in the main text. This contribution will be treated separately in Appendix \ref{app:latticePotential}. Once the lattice potential is added, the quadratic term in $X_{\mathbf q}$ can be absorbed into the lattice sector, namely into the coefficient $\alpha$ of the lattice free-energy model [see Eq.~\eqref{eq:appLatticePotential}].

Because the coupling is linear, the lattice displacement $X_{\mathbf q}$ is directly driven by the electronic order $\psi_{\mathbf q}$ at the same momentum. The hysteretic behavior encoded in the lattice memory is therefore transferred to the electronic order as well. Consequently, only the free-energy contribution associated with the nesting momentum is relevant for the phase transition discussed in the main text. For this reason, we retain only the single-momentum free energy in Eq.~\eqref{eq:electronFreeEnergy}.

\section{First-Principles Simulations}\label{app:DFT}
The lattice energy landscapes shown in Fig.~\ref{fig:latticeInstability}(c) are obtained from the first-principles density functional theory calculations. We use the Vienna {\it Ab initio} Simulation Package (VASP)\,\cite{kresse1996efficiency,kresse1996efficient} together with the projector augmented-wave (PAW) method\,\cite{kresse1999ultrasoft} and the Perdew-Burke-Ernzerhof (PBE) generalized-gradient functional\,\cite{perdew1996generalized}. To describe the interlayer van der Waals (vdW) interactions, we include the DFT-D3 corrections with Becke--Johnson damping (IVDW=12)\,\cite{grimme2010consistent,grimme2011effect}. The calculations use a plane-wave kinetic-energy cutoff of 400\,eV, and an electronic convergence threshold of $10^{-6}$\,eV, a Gaussian smearing width of 0.05\,eV, and a $\Gamma$-centered $1\times6\times1$ $k$-mesh. We set the graphene lattice constant to $a=2.46$~\AA, the interlayer spacing to $d_0=3.35$~\AA, and include a $15$~\AA{} vacuum to suppress periodic images. The undistorted stack is first relaxed at fixed cell until all residual forces are below $0.01$\,eV/\AA, which defines the equilibrium configuration $X_{\vb*{q}}=0$. All distorted structures are then evaluated as static energies relative to this relaxed reference.

The shear distortions are imposed in a rectangular supercell whose long axis lies along the zigzag direction, parallel to the $M$-$K$ line. This choice ensures that a longitudinal modulation along $M$-$K$ is commensurate with the supercell reciprocal vector. With $N_1=80$ unit cells along this axis, the supercell contains $1920$ carbon atoms, and the longest commensurate modulation corresponds to $q_x\sim1/80$ ($\lambda=N_1 a\approx197$~\AA). This wavevector is set by the tractability of the supercell size. While it remains larger than the Fermi-surface nesting wavevector shown in Fig.~\ref{fig:FermiSurfNesting}, it still captures the qualitative structure of the long-wavelength shear potential. The distortion is introduced as a static layer-dependent in-plane displacement:
\begin{equation}
u_x(\ell, x) = e_\ell\, A \sin\left(\frac{2\pi x}{L_1} \right), \qquad u_y=u_z=0,
\label{eq:appShearDisplacement}
\end{equation}
where $\ell$ is the layer index, $L_1=N_1 a$, and $A$ is the amplitude. The sign pattern $\{e_\ell\}$ selects the mode: $\vb*{e}=(+,-,-,-,-,-)$ for the single-layer shear and $\vb*{e}=(-,+,+,+,+,-)$ for the outer-layer shear shown in Fig.~\ref{fig:latticeInstability}(c). We scan 20 amplitudes from $A/a=0$ to $2.0$, with $X_{\vb*{q}}\equiv A$ measured in units of $a$.

To isolate the inter-block coupling from the intra-layer elastic energy, we subtract matched single-block references that are displaced in phase by the same sinusoidal profile, i.e.~Eq.~\eqref{eq:appShearDisplacement}, in supercells of identical volume. In this way, the vacuum contribution and the intra-layer elastic cost cancel:
\begin{align}
E_{\rm inter}^{\,(1\text{-}5)} &= E_{6\rm L}^{(+,-,-,-,-,-)} - E_{1\rm L} - E_{5\rm L},\\
E_{\rm inter}^{\,(2\text{-}4)} &= E_{6\rm L}^{(-,+,+,+,+,-)} - 2\,E_{1\rm L} - E_{4\rm L},
\end{align}
where $E_{n\rm L}(A)$ denotes the energy of an $n$-layer block displaced in phase. The residual $E_{\rm inter}(X_{\vb*{q}})$ is the energy associated with the inter-block interface(s) opened by the distortion. Both energy landscapes are strongly anharmonic, developing a second metastable minimum at finite $X_{\vb*{q}}$ whose energy is comparable to that of the relaxed state. 

\section{Anharmonic Lattice Potential}\label{app:latticePotential}

To construct a tractable description of the first-principles lattice-potential landscape shown in Fig.~\ref{fig:latticeInstability} of the main text, we adopt a Landau--Devonshire expansion that preserves its essential anharmonic structure. Specifically, we model the lattice potential by a sixth-order function as
\begin{equation}\label{eq:appLatticePotential}
\mathcal F_{\mathrm{lat}}(X_{\mathbf q}) = \alpha X_{\mathbf q}^2 + \beta  X_{\mathbf q}^4 + \gamma X_{\mathbf q}^6 .
\end{equation}
Throughout the following discussion, all parameters are taken to be dimensionless. For simplicity, we neglect the explicit temperature and doping dependence of the sixth-order term and absorb the overall scale of the lattice potential into the constant $\gamma$. This simplified form is sufficient for efficient minimization of the coupled electron--lattice free energy and for capturing the doping hysteresis discussed in the main text.

Following a recent study of related lattice anharmonicity\,\cite{tang2026bistable}, we parametrize the temperature and doping dependence of the lower-order coefficients as
\begin{equation}\label{eq:appLatticeCoefficients}
\alpha = c_1 T^2 + c_2, \quad \beta  = c_3 T + c_4 n_{\mathrm e} + c_5.
\end{equation}
The coefficient $\alpha$ represents the harmonic lattice stiffness and controls the underlying second-order structural tendency. In the regime considered here, however, the lattice is not expected to undergo spontaneous symmetry breaking; rather, a metastable high-symmetry configuration remains present throughout the parameter space. The precise temperature dependence of $\alpha$ primarily affects the shape of the erasure boundary and is not essential to the disappearance of hysteresis at elevated temperatures. We therefore choose a quadratic temperature dependence for $\alpha$ in order to avoid a sign change. In addition, we do not include an explicit doping dependence of $\alpha$, since away from the VHS and $n_{\rm bump}$, the induced by the electron--lattice coupling is quadratic. This doping-dependent renormalization of the harmonic lattice stiffness is already accounted for by the coupled electron--lattice free energy in Eq.~\eqref{eq:freeEnergyEPC}. We therefore exclude this contribution from the bare coefficient $\alpha$ to avoid double counting.

\begin{figure*} [!t]
\centering 
\includegraphics[width=17cm]{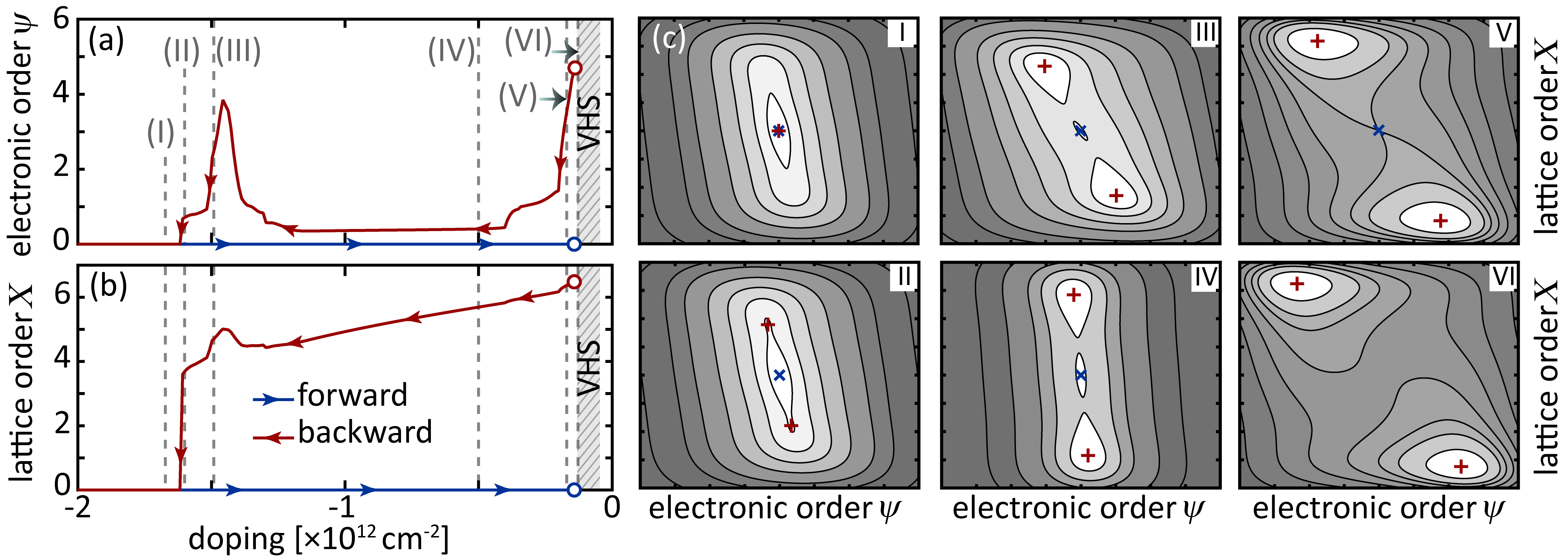}\vspace{-2mm}
\caption{(a,b) Electronic and lattice-order hysteresis, shown for the same quantities as in Figs.~\ref{fig:dopingHysteresis}(c,d). The gray dashed lines mark the six representative doping values used in panel (c). (c) Free-energy landscapes of the coupled electronic-lattice model $F(\psi,X)$ at those selected doping values. Darker regions represent higher free energy. Red and blue crosses mark the corresponding metastable (high-symmetry and low-symmetry) states along the forward and backward doping sweeps, respectively.}
\label{fig:energyScape}
\end{figure*}

The quartic coefficient $\beta$ instead controls the strength of the anharmonicity and is the key parameter governing the emergence of first-order behavior. In particular, the distinction between a potential with a single minimum and one with multiple metastable minima is determined by the structure of Eq.~\eqref{eq:appLatticePotential}, as illustrated in Fig.~\ref{fig:potentialLandscape}. The corresponding boundary is given by
\begin{equation}
\frac{1}{3}\beta^2-\alpha\gamma=0,
\qquad (\beta<0)\,.
\end{equation}
Accordingly, only when $\beta < \beta_c =-\sqrt{3\alpha \gamma}$ does the system develop metastable lattice configurations beyond the high-symmetry state. Experimentally, the memory state can be erased away from both the VHS and $n_{\rm bump}$\,\cite{zhao2026hysteretical}, suggesting that the metastability boundary $\beta=\beta_c$ can be crossed by varying either temperature or doping. We capture this behavior through the leading-order linear dependence of $\beta$ on both variables in Eq.~\eqref{eq:appLatticeCoefficients}. Throughout this work, we set $\gamma=1.11\times 10^{-5}$, $c_1=4\times 10^{-5}$, $c_2=4\times 10^{-3}$, $c_3=3.65\times 10^{-6}$, $c_4=-2.19\times 10^{-4}$, and $c_5=-7.3 \times 10^{-4}$.

\section{Evolution of Free Energy Landscape and Metastable States}\label{app:FreeEnergyEvolution}

To illustrate the first-order phase transition and the doping-induced hysteretic process, we examine in more detail the forward and backward sweeps discussed in Sec.~\ref{sec:dopingHysteresis}, and present the corresponding free-energy landscapes $\mathcal F[\psi_{\mathbf q},X_{-\mathbf q}]$ of the two coupled order parameters in Fig.~\ref{fig:energyScape}.

Doping level I corresponds to a $(T,n_{\mathrm e})$ point far from the VHS, where no substantial electronic instability is present. In this regime, the electronic free energy remains purely parabolic, with $a(T,n_{\mathrm e}) > 0$ in Eq.~\eqref{eq:electronCoefficient}, so no spontaneous electronic symmetry breaking occurs. At the same time, the lattice potential in Eq.~\eqref{eq:latticePotential} also supports only a single minimum because $\beta > \beta_c$. The coupled free-energy landscape therefore contains only one stable minimum at $(\psi,X)=(0,0)$, corresponding to the fully symmetric state [see Fig.~\ref{fig:energyScape}(c)].

As doping is tuned toward the CNP, the lattice potential begins to change as $\beta$ falls below $\beta_c$. According to the discussion in Appendix \ref{app:latticePotential}, this change produces secondary metastable states in the lattice potential, which is a characteristic consequence of anharmonicity. Meanwhile, the electronic susceptibility $\chi({\vb*{q}})$ also grows, but in dopings II--IV it is still not strong enough to trigger a CDW phase transition. As a result, the coupled free-energy landscape in these dopings contains three local minima [see Fig.~\ref{fig:energyScape}(c)]. The high-symmetry minimum (blue crosses) corresponds to the state with neither lattice nor electronic order, while the two low-symmetry minima (red crosses) represent the metastable lattice-distorted states. Due to the linear electron-phonon coupling between the two order parameters, the landscape is tilted along a diagonal direction, so that the two lattice-distorted states are accompanied by nonzero electronic orders of opposite sign.

During the forward sweep starting from doping level I, the system remains adiabatically connected to the high-symmetry minimum even after the low-symmetry metastable states appear. Thus, although the free-energy landscape already develops additional minima in dopings II--IV, the system stays trapped in the no-order branch [blue lines in Figs.~\ref{fig:energyScape}(a) and (b)]. Even at doping level III, where $\chi({\vb*{q}})$ is already significantly enhanced, it is still insufficient to destabilize the symmetric state. Consequently, the order parameters stay at zero throughout the forward sweep.

When the doping is tuned close to the VHS, for instance at doping level V, the high-symmetry state still survives, but its potential well has already become shallow and only weakly stable [see Fig.~\ref{fig:energyScape}(c)]. By contrast, the two low-symmetry metastable states become more favorable. As the doping is tuned even closer to the VHS, the electronic susceptibility $\chi({\vb*{q}})$ becomes strong enough to drive a sign change of the coefficient $a(T,n_{\mathrm e})$ in Eq.~\eqref{eq:electronCoefficient}. In the free-energy landscape, this corresponds to the collapse of the high-symmetry minimum. Once the electronic sector spontaneously breaks symmetry, the system must fall into one of the two low-symmetry minima, and the corresponding lattice distortion is selected at the same time. This abrupt transfer between distinct minima is precisely what produces the jump of the order parameters in Figs.~\ref{fig:energyScape}(a) and (b).

After this symmetry breaking has been triggered by the VHS, the system can no longer return smoothly to the high-symmetry branch when the doping is reduced back toward dopings V and IV, which is the defining feature of a first-order phase transition. Instead, during the backward sweep, both the electronic and lattice order parameters remain trapped in the low-symmetry minima. This asymmetry between the two paths is the origin of the doping hysteresis discussed in Sec.~\ref{sec:dopingHysteresis}.

Although the free-energy landscapes in dopings II--V share the same qualitative structure, their quantitative shapes change strongly with doping. As emphasized in Sec.~\ref{sec:dopingHysteresis}, once the system is trapped in an anharmonic metastable branch, the magnitude of the electronic order is controlled sensitively by the susceptibility $\chi({\vb*{q}})$. This leads to the nontrivial evolution of the backward-sweep order parameters. Near doping level V, close to the VHS, the large susceptibility strongly tilts the landscape toward the low-symmetry corners and therefore produces a large hysteresis amplitude. Moving away from the VHS toward doping level IV rapidly weakens $\chi({\vb*{q}})$ and correspondingly reduces the order parameter, although it remains finite. Near doping level III, the susceptibility is enhanced again around $n_{\rm bump}$, associated with the band top of the second band, which produces the bump structure in the backward sweep. Once the doping moves away from that feature, the bump quickly disappears and the order parameter returns to a small but finite value in doping level II. 

Eventually, when the doping is tuned all the way back to doping level I, the lattice potential no longer supports multiple local minima. The previously established ordered state is then lost, and the system undergoes a second first-order jump back to the unique high-symmetry minimum shown in Fig.~\ref{fig:energyScape}(c). This final jump closes the hysteresis loop in Figs.~\ref{fig:energyScape}(a) and (b).

\bibliography{refs}

\end{document}